\documentclass[pdflatex]{sn-jnl}

\usepackage[numbers,sort&compress]{natbib}
\makeatletter
\def\bibfont{\reset@font\fontfamily{\rmdefault}\normalsize\selectfont}
\makeatother
\usepackage{caption}
\usepackage{subcaption}   
\usepackage{graphicx}%
\usepackage{multirow}%
\usepackage{amsmath,amssymb,amsfonts}%
\usepackage{amsthm}%
\usepackage{mathrsfs}%
\usepackage[title]{appendix}%
\usepackage{xcolor}%
\usepackage{textcomp}%
\usepackage{manyfoot}%
\usepackage{booktabs}%
\usepackage{algorithm}%
\usepackage{algorithmicx}%
\usepackage{algpseudocode}%
\usepackage{listings}%
\usepackage{tabularx}
\usepackage{subcaption}
\usepackage{enumitem}
\usepackage{rotating}  

\newcommand{\Msun}{\ensuremath{\,\mathrm{M}_\odot}}
\newcommand{\Rsun}{\ensuremath{\,\mathrm{R}_\odot}}

\newcommand{\edfig}{Extended Data Fig.}
\newcommand{\edfigs}{Extended Data Figs.}
\newcommand{\edtab}{Extended Data Table}

\def\mso{\,\mathrm{M_\odot}}

\newcounter{extfig}
\newenvironment{extendeddata}[1][H]{%
    \begin{figure}[#1]%
    \centering
    \renewcommand{\thefigure}{\arabic{extfig}}%
    \renewcommand{\figurename}{Extended Data Fig.}%
    \refstepcounter{extfig}%
}{%
    \end{figure}%
}
\newenvironment{extendeddatasideways}{%
    \begin{sidewaysfigure}%
    \centering
    \renewcommand{\thefigure}{\arabic{extfig}}%
    \renewcommand{\figurename}{Extended Data Fig.}%
    \refstepcounter{extfig}%
}{%
    \end{sidewaysfigure}%
}

\newcounter{exttab}
\newcommand{\extdatatable}{%
  \refstepcounter{exttab}%
  \renewcommand{\thetable}{\arabic{exttab}}%
  \renewcommand{\tablename}{Extended Data Table}%
}

\theoremstyle{thmstyleone}%
\theoremstyle{thmstyletwo}%

\theoremstyle{thmstylethree}%

\begin{document}

\title[Stellar mergers]{The dominance of products of stellar mergers among core-helium-burning massive stars}


\makeatletter
\newcounter{sn@affno}
\gdef\sn@affilout{}
\gdef\sn@numlist{}

\newcommand{\newaffil}[2]{%
  \expandafter\gdef\csname sn@aff@body@#1\endcsname{#2}}

\newcommand{\sn@one}[1]{%
  \expandafter\ifx\csname sn@aff@body@#1\endcsname\relax
    \PackageError{affauto}{Affiliation key `#1' was never declared}%
      {Add \string\newaffil{#1}{...} before the author list.}%
  \fi
  \expandafter\ifx\csname sn@aff@num@#1\endcsname\relax
    \stepcounter{sn@affno}%
    \expandafter\xdef\csname sn@aff@num@#1\endcsname{\thesn@affno}%
    \protected@xdef\sn@affilout{\sn@affilout\protect\sn@emit{\thesn@affno}{#1}}%
  \fi
  \edef\sn@tmp{\csname sn@aff@num@#1\endcsname}%
  \ifx\sn@numlist\@empty \global\let\sn@numlist\sn@tmp
  \else \xdef\sn@numlist{\sn@numlist,\sn@tmp}\fi}

\newcommand{\sn@assign}[1]{\gdef\sn@numlist{}%
  \@for\sn@k:=#1\do{\expandafter\sn@one\expandafter{\sn@k}}}

\DeclareRobustCommand{\sn@emit}[2]{%
  \ifnum#1=1\relax
    \affil*[#1]{\csname sn@aff@body@#2\endcsname}%
  \else
    \affil[#1]{\csname sn@aff@body@#2\endcsname}%
  \fi}

\newcommand{\mainauthor}[2]{%
  \sn@assign{#1}\expandafter\author\expandafter*\expandafter[\sn@numlist]{#2}}
\newcommand{\coauthor}[2]{%
  \sn@assign{#1}\expandafter\author\expandafter[\sn@numlist]{#2}}

\newcommand{\printaffils}{\sn@affilout}
\newcommand{\naffils}{\thesn@affno}
\makeatother

\newaffil{columbia}{\orgdiv{Department of Astronomy}, \orgname{Columbia University}, \orgaddress{\street{Pupin Hall, 538 W 120th St}, \city{New York City}, \postcode{10027}, \state{New York}, \country{U.S.A}}}
\newaffil{cab}{\orgname{Centro de Astrobiolog\'{i}a (CSIC-INTA)}, \orgaddress{\street{Ctra. Torrej\'{o}n a Ajalvir km 4}, \city{Torrej\'{o}n de Ardoz}, \postcode{28850}, \state{Madrid}, \country{Spain}}}
\newaffil{bonn}{\orgname{Argelander-Institut f\"{u}r Astronomie, Universit\"{a}t Bonn}, \orgaddress{\street{Auf dem H\"{u}gel 71}, \city{Bonn}, \postcode{DE-53121}, \country{Germany}}}
\newaffil{mpifr}{\orgname{Max-Planck-Institut f\"{u}r Radioastronomie}, \orgaddress{\street{Auf dem H\"{u}gel 69}, \city{Bonn}, \postcode{53121}, \country{Germany}}}
\newaffil{cornell}{\orgdiv{Department of Physics}, \orgname{Cornell University}, \orgaddress{\street{109 Clark Hall}, \city{Ithaca}, \postcode{14853-2501}, \state{New York}, \country{U.S.A}}}
\newaffil{iac}{\orgname{Instituto de Astrof\'{i}sica de Canarias}, \orgaddress{\street{C. V\'{i}a L\'{a}ctea, s/n}, \city{La Laguna}, \postcode{38205}, \state{Santa Cruz de Tenerife}, \country{Spain}}}
\newaffil{ull}{\orgdiv{Dpto. Astrof\'{i}sica}, \orgname{Universidad de La Laguna}, \orgaddress{\street{Av. Astrof\'{i}sico Francisco S\'{a}nchez}, \city{La Laguna}, \postcode{38206}, \state{Santa Cruz de Tenerife}, \country{Spain}}}
\newaffil{ari}{\orgname{Zentrum f\"{u}r Astronomie der Universit\"{a}t Heidelberg, Astronomisches Rechen-Institut}, \orgaddress{\street{M\"{o}nchhofstr. 12-14}, \city{Heidelberg}, \postcode{69120}, \country{Germany}}}
\newaffil{hits}{\orgname{Heidelberger Institut f\"{u}r Theoretische Studien}, \orgaddress{\street{Schloss-Wolfsbrunnenweg 35}, \city{Heidelberg}, \postcode{69118}, \country{Germany}}}
\newaffil{mpia}{\orgname{Max-Planck-Institut f\"{u}r Astronomie}, \orgaddress{\street{K\"{o}nigstuhl 17}, \city{Heidelberg}, \postcode{D-69117}, \country{Germany}}}
\newaffil{tdli}{\orgname{Tsung-Dao Lee Institute, Shanghai Jiao Tong University}, \orgaddress{\street{No. 1 Lisuo Road}, \city{Shanghai}, \postcode{201210}, \country{China}}}
\newaffil{mpa}{\orgname{Max-Planck-Institut f\"{u}r Astrophysik}, \orgaddress{\street{Karl-Schwarzschild-Stra\ss{}e 1}, \city{Garching bei M\"{u}nchen}, \postcode{D-85748}, \country{Germany}}}
\newaffil{eso}{\orgname{European Southern Observatory}, \orgaddress{\street{Karl-Schwarzschild-Stra\ss{}e 2}, \city{Garching bei M\"{u}nchen}, \postcode{85748}, \country{Germany}}}
\newaffil{potsdam}{\orgdiv{Institut f\"{u}r Physik und Astronomie}, \orgname{Universit\"{a}t Potsdam}, \orgaddress{\street{Karl-Liebknecht-Str. 24/25}, \city{Potsdam}, \postcode{14476}, \country{Germany}}}
\newaffil{ufrn}{\orgdiv{Escola de Ci\^{e}ncias e Tecnologia}, \orgname{Universidade Federal do Rio Grande do Norte}, \orgaddress{\city{Natal}, \postcode{59072-970}, \state{RN}, \country{Brazil}}}
\newaffil{api}{\orgdiv{Anton Pannekoek Institute for Astronomy}, \orgname{University of Amsterdam}, \orgaddress{\street{Science Park 904}, \city{Amsterdam}, \postcode{1098 XH}, \country{The Netherlands}}}
\newaffil{newcastle}{\orgdiv{School of Mathematics, Statistics and Physics}, \orgname{Newcastle University}, \orgaddress{\city{Newcastle upon Tyne}, \postcode{NE1 7RU}, \country{UK}}}
\newaffil{kuleuven}{\orgdiv{Leuven Centre for Astrophysics}, Institute of Astronomy, \orgname{KU Leuven}, \orgaddress{\street{Celestijnenlaan 200D bus 2401}, \postcode{3001}, \city{Leuven}, \country{Belgium}}}
\newaffil{rob}{\orgname{Royal Observatory of Belgium}, \orgaddress{\street{Avenue Circulaire/Ringlaan 3}, \city{Brussels}, \postcode{B-1180}, \country{Belgium}}}
\newaffil{sheffield}{\orgdiv{Department of Physics \& Astronomy}, \orgname{University of Sheffield}, \orgaddress{\street{Hounsfield Road}, \city{Sheffield}, \postcode{S3 7RH}, \country{UK}}}
\newaffil{villanova}{\orgdiv{Department of Astrophysics and Planetary Science}, \orgname{Villanova University}, \orgaddress{\street{800 Lancaster Ave}, \city{Villanova}, \postcode{19085}, \state{Pennsylvania}, \country{U.S.A}}}
\newaffil{on}{\orgname{Observat\'{o}rio Nacional}, \orgaddress{\street{R. Gen. Jos\'{e} Cristino 77, Vasco da Gama}, \city{Rio de Janeiro}, \postcode{20921-400}, \state{RJ}, \country{Brazil}}}
\newaffil{cambridge}{\orgdiv{Institute of Astronomy}, \orgname{University of Cambridge}, \orgaddress{\street{Madingley Road}, \city{Cambridge}, \postcode{CB3 0HA}, \country{UK}}}
\newaffil{surrey}{\orgdiv{Department of Physics}, \orgname{University of Surrey}, \orgaddress{\city{Guildford}, \postcode{GU2 7XH}, \country{UK}}}
\newaffil{telaviv}{\orgdiv{School of Physics and Astronomy}, \orgname{Tel Aviv University}, \orgaddress{\city{Tel Aviv}, \postcode{6997801}, \country{Israel}}}
\newaffil{monash}{\orgdiv{School of Physics and Astronomy}, \orgname{Monash University}, \orgaddress{\city{Clayton}, \postcode{3800}, \state{Victoria}, \country{Australia}}}
\newaffil{ozgrav}{\orgname{OzGrav: The ARC Centre of Excellence for Gravitational Wave Discovery}, \orgaddress{\country{Australia}}}
\newaffil{gent}{\orgname{Sterrenkundig Observatorium, Universiteit Gent}, \orgaddress{\street{Krijgslaan 281 S9}, \city{Gent}, \postcode{9000}, \country{Belgium}}}
\newaffil{wyoming}{\orgdiv{Department of Physics and Astronomy}, \orgname{University of Wyoming}, \orgaddress{\street{1000 E. University Ave., Dept. 3905}, \city{Laramie}, \postcode{82071}, \state{Wyoming}, \country{U.S.A}}}
\newaffil{zah}{\orgdiv{Zentrum f\"{u}r Astronomie (ZAH), Institut f\"{u}r Theoretische Astrophysik}, \orgname{Universit\"{a}t Heidelberg}, \orgaddress{\street{Albert Ueberle Str. 2}, \city{Heidelberg}, \postcode{69120}, \country{Germany}}}
\newaffil{padova}{\orgdiv{Dipartimento di Fisica e Astronomia Galileo Galilei}, \orgname{Universit\`{a} di Padova}, \orgaddress{\street{Vicolo dell'Osservatorio 3}, \city{Padova}, \postcode{I-35122}, \country{Italy}}}
\newaffil{ulb}{\orgdiv{Institut d'Astronomie et d'Astrophysique}, \orgname{Universit\'{e} Libre de Bruxelles}, \orgaddress{\street{CP 226}, \city{Brussels}, \postcode{B-1050}, \country{Belgium}}}
\newaffil{arizona}{\orgname{Steward Observatory, Department of Astronomy, University of Arizona}, \orgaddress{\street{933 N. Cherry Ave.}, \city{Tucson}, \postcode{85721}, \state{Arizona}, \country{U.S.A}}}
\newaffil{nbi}{\orgdiv{Niels Bohr Institute}, \orgname{University of Copenhagen}, \orgaddress{\street{Blegdamsvej 17}, \city{Copenhagen}, \postcode{2100}, \country{Denmark}}}
\newaffil{armagh}{\orgname{Armagh Observatory and Planetarium}, \orgaddress{\street{College Hill}, \city{Armagh}, \postcode{BT61 9DG}, \country{Northern Ireland, UK}}}
\newaffil{keele}{\orgname{Lennard-Jones Laboratories, Keele University}, \orgaddress{\city{Keele}, \postcode{ST5 5BG}, \country{UK}}}
\newaffil{nanjing}{\orgdiv{School of Astronomy and Space Science}, \orgname{Nanjing University}, \orgaddress{\city{Nanjing}, \postcode{210023}, \country{PR China}}}
\newaffil{nanjing-klmaa}{\orgdiv{Key Laboratory of Modern Astronomy and Astrophysics, Ministry of Education}, \orgname{Nanjing University}, \orgaddress{\city{Nanjing}, \postcode{210023}, \country{PR China}}}

\mainauthor{columbia}{\fnm{Athira} \sur{Menon}}\email{aam2371@columbia.edu}
\coauthor{cab}{\fnm{Lee R.} \sur{Patrick}}
\coauthor{bonn,mpifr}{\fnm{Norbert} \sur{Langer}}
\coauthor{cornell}{\fnm{Jerry} \sur{Wang}}
\coauthor{columbia}{\fnm{Jared A.} \sur{Goldberg}}
\coauthor{iac,ull}{\fnm{Danny} \sur{Lennon}}
\coauthor{columbia}{\fnm{Nathaniel A.} \sur{Rodgers}}
\coauthor{hits,ari}{\fnm{Fabian R. N.} \sur{Schneider}}
\coauthor{tdli}{\fnm{Xiao-Tian} \sur{Xu}}
\coauthor{gent}{\fnm{Andrea} \sur{Ercolino}}
\coauthor{mpa}{\fnm{Harim} \sur{Jin}}
\coauthor{bonn}{\fnm{Abel} \sur{Schootemeijer}}
\coauthor{eso}{\fnm{Jakub} \sur{Klencki}}
\coauthor{kuleuven}{\fnm{Daniel} \sur{Pauli}}
\coauthor{ufrn}{\fnm{Leonardo A.} \sur{Almeida}}
\coauthor{iac,ull}{\fnm{Sara R.} \sur{Berlanas}}
\coauthor{api}{\fnm{Julia} \sur{Bodensteiner}}
\coauthor{rob}{\fnm{Nikolay} \sur{Britavskiy}}
\coauthor{sheffield}{\fnm{Paul} \sur{Crowther}}
\coauthor{api}{\fnm{Alex} \sur{de Koter}}
\coauthor{villanova}{\fnm{Matthias} \sur{Fabry}}
\coauthor{on}{\fnm{Danilo} \sur{Ferreira da Rocha}}
\coauthor{cambridge,surrey}{\fnm{Avishai} \sur{Gilkis}}
\coauthor{newcastle}{\fnm{Jan} \sur{Henneco}}
\coauthor{surrey}{\fnm{Robert} \sur{Izzard}}
\coauthor{telaviv}{\fnm{Zehava} \sur{Katabi}}
\coauthor{rob}{\fnm{Laurent} \sur{Mahy}}
\coauthor{monash,ozgrav}{\fnm{Ilya} \sur{Mandel}}
\coauthor{wyoming}{\fnm{Max} \sur{Moe}}
\coauthor{potsdam}{\fnm{Lidia M.} \sur{Oskinova}}
\coauthor{zah,padova}{\fnm{Amedeo} \sur{Romagnolo}}
\coauthor{ulb}{\fnm{Sophie} \sur{Rosu}}
\coauthor{kuleuven}{\fnm{Hugues} \sur{Sana}}
\coauthor{ari}{\fnm{Andreas A. C.} \sur{Sander}}
\coauthor{arizona}{\fnm{Koushik} \sur{Sen}}
\coauthor{telaviv}{\fnm{Tomer} \sur{Shenar}}
\coauthor{nbi}{\fnm{Alejandro} \sur{Vigna G\'{o}mez}}
\coauthor{mpia}{\fnm{Jaime I.} \sur{Villase\~{n}or}}
\coauthor{armagh}{\fnm{Jorick S.} \sur{Vink}}
\coauthor{keele}{\fnm{Jacco Th.} \sur{van Loon}}
\coauthor{nanjing,nanjing-klmaa,mpa}{\fnm{Chen} \sur{Wang}}

\printaffils

\abstract{Massive stars ($\gtrsim$8\Msun) drive the evolution of star-forming galaxies. Across different metallicities, $\sim$70\% of them are born with a binary companion that is close enough to induce mass transfer. In about half of these systems, the mass transfer is expected to become unstable and lead to the merger of the two stars. The products of these binary mergers have structures and compositions that differ greatly from those of stars born single. We compute grids of detailed one-dimensional binary-merger models using two different merger prescriptions, at solar and Small Magellanic Cloud (SMC) metallicities. Owing to their higher birth probabilities and longer core-helium-burning lifetimes than single stars of the same mass, we find that the products of binary mergers dominate the predicted population of core-helium-burning massive stars, even for conservative assumptions of binary-merger rates, and independent of the merger prescription. Our comparison with data from a recent large spectroscopic survey of massive stars in the SMC reveals that the inclusion of merger products is essential in reproducing the observed numbers of blue and red supergiants. Because of their high effective temperatures, parts of our synthetic core-helium-burning merger population overlap with the main sequence, which resolves the long-standing problem of the absence of a post-main-sequence gap in the Hertzsprung-Russell diagram of massive stars. Our results place products of stellar mergers as essential contributors to the stellar populations of galaxies, and argue for a vital role of binary mergers in galactic chemical enrichment and in the demographics of core-collapse supernovae across cosmic time.}
\maketitle
Massive stars ($\rm M \gtrsim8\,\Msun$) regulate star formation, dominate galactic feedback through their radiation, winds, and supernovae, and produce the key elements essential for life. Understanding  their evolution has taken on renewed urgency in light of new and forthcoming facilities that observe our Universe across cosmic time. The Vera C. Rubin Observatory, running the Legacy Survey of Space and Time (LSST), will detect millions of supernovae over its decadal run \citep{lsst2019}, interpreting which requires detailed predictions of the late-stage core-envelope structures of their progenitors. Observations with the James Webb Space Telescope (JWST) have reported several galaxies at redshift $z\gtrsim6$  \citep{cameron2023, zhu2026, watanabe2026},  offering an observational window into the earliest stages of galactic chemical evolution. 



Across environments from solar to the Small Magellanic Cloud metallicities, nearly 70\% of young, main-sequence (MS) massive stars are observed to be in binary systems with companion stars, most of which are close enough to interact via mass transfer  \citep{sana2012, almeida2017, moe2017, offner2023,  sana2025}. Curiously, the majority of evolved, post-MS massive stars are observed to be single \citep{patrick2022, britavskiy2025, patrick2025, neugent2021}. These stars are likely undergoing core helium(He) burning, the longest phase of post-MS massive stars \citep[see, e.g.,][]{kippenhahn2013}.


Models of single stars expand rapidly after the MS phase, swelling into red supergiants (RSGs) with radii exceeding 200\Rsun\,and effective surface temperatures of $T_\mathrm{eff} \lessapprox 4{,}000$\,K. This rapid transition between the MS and RSG phases leads to a sparsely populated post-MS gap in the Hertzsprung-Russell (HR) diagram \citep[e.g.,][]{kippenhahn1990, langer1991, maeder2001}. Observations, however, contradict this prediction: this `Hertzsprung gap' is filled with hot, blue supergiants (BSGs) with hydrogen-rich envelopes, radii of $\lesssim 70\,\Rsun$ and effective temperatures of $8{,}000$--$30{,}000$\,K \citep[e.g.,][]{fitzpatrick1990, vink2010, deburgos2023}. In several environments, the number of BSGs even exceeds that of RSGs  \citep{humphreys1984, langer1995, eggenberger2002, schootemeijer2019, humphreys1979, massey1998, massey2003}. Although choices of poorly constrained physics, such as internal mixing or mass loss, can produce blue core He-burning single stars and increase the predicted blue-to-red supergiant ratio ($B/R$) \citep{langer1995, langer2012, eldridge2022, maeder1987, schootemeijer2019}, synthetic populations built solely from single-star models generally retain a pronounced post-MS gap, particularly at its blue end \citep{tuchman1990, schaerer1998, langer1995}. We confirm this at SMC metallicity (see Methods).
This long-standing tension between the observed number and HR diagram positions of BSGs and the theoretical post-MS gap constitutes the `blue supergiant problem' [e.g., \citealp{langer1995, vink2025}]. 



Across metallicities, detailed grids of binary models show that in most systems, mass transfer is initiated when the more massive star leaves the MS [e.g., \citealp{langer2020, xu2025, jin2025, henneco2024a, schurmann2025, fragos2022, andrews2025}]. In these model grids, the mass transfer remains stable in about half of the cases. The mass donors, which are stripped of a large fraction of their H-rich envelopes, become mostly very hot and optically too faint to be counted towards the $B/R$ value (see Methods for more on stripped stars). If the mass gainer in a binary, or both components of a binary merger, are core hydrogen burning stars, the product may rejuvenate, i.e., its convective core grows to the mass it would have in a single star of the same mass \citep{braun1995, hurley2002, langer2020, renzo2023}, so that the subsequent evolution is like a born-alone star.
While complete rejuvenation is not guaranteed in all cases \citep{xu2025_2, renzo2021, braun1995, jin2026}, mass-gainers and MS-merger products are often represented by single-star models in synthetic populations as they are not expected to produce BSGs more readily than single stars, and we also follow this ansatz.

In this paper, we focus on binaries that merge after the initially more massive component departs from the MS. In these systems, the merger stars are not thought to rejuvenate \citep{menon2024, schneider2024}. Consequently, one-dimensional (1D) models of post-MS merger products have lower core-to-envelope mass ratios than single-star models of the same mass. As such, among common hydrogen-rich binary interaction products, they differ most strongly in their internal structures from single stars. 
It has been shown in the past that lower core-to-envelope mass ratios favour the formation of BSGs \citep{menon2017, menon2024, farrell2022, schneider2024, justham2014, braun1995, weiss1983}.  A prime example of such a merger product is the BSG progenitor of the best-observed supernova to date, SN~1987A \citep{pods1990, pods1992b, vanbeveren2013, menon2017, urushibata2018}.  Current population models account for post-MS merger products as single-star models \citep[e.g.][]{hurley2002, eldridge2017, andrews2025}, mainly due to the lack of model grids available for these stars. 

We construct a core He-burning massive-star population for solar and Small Magellanic Cloud (SMC) metallicities, which  incorporates detailed models of post-MS binary mergers, and quantify their contribution alongside other evolutionary channels. We  compare our theoretical findings with our spectroscopically derived numbers of massive post-MS stars in the SMC, a valuable laboratory for stellar evolution mirroring the metal-poor environment of the early Universe.

\section{Grid of post-main-sequence binary-merger models}

Most post-MS mergers occur in binaries with initial mass ratios of $q\lesssim0.5$  [e.g., \citealp{deMink2014, henneco2024a, langer2020}], where $q$ is the ratio of the initial masses of the secondary to primary star. They enter a common-envelope phase when mass transfer becomes dynamically unstable, the secondary cannot accrete on its thermal timescale, or tidal interactions trigger the Darwin instability \citep{henneco2024a, schneider2026, ivanova2002c, schurmann2024}. Such common-envelope episodes are typically initiated by post-MS primary stars that develop a strong H-burning shell source, which drives rapid envelope expansion \citep{langer2020, xu2025, jin2025, henneco2024a, schneider2026} and causes the engulfment of the secondary MS star. The MS star spirals in the envelope due to viscous drag forces and eventually gets tidally disrupted in the gravitational field of the He core of the primary \citep{ivanova2002a, ivanova2002b, ivanova2002c, ballone2023}. Since the energy released by orbital shrinkage is generally smaller than the envelope binding energy, only part of the envelope is ejected, except when it is very loosely bound, in which case the binary may avoid merging. We assume no mass loss in our merger scheme (see Methods).

Such mergers may trigger mixing processes in the H-rich envelope, with some envelope material getting mixed into the He-core of the primary in extreme cases \citep{ivanova2002a, ivanova2002b, ivanova2002c}. Although multi-dimensional simulations of such mergers cannot yet resolve these flows \citep[e.g.,][]{chatzopoulos2020, shiber2024, ballone2023} and no consensus exists on how to model this phase \citep{schneider2026, ropke2023}, incorporating envelope mixing was critical in reproducing the observed properties of the BSG progenitor \citep{menon2017, urushibata2018} and the explosion \citep{menon2019, utrobin2021, alp2019, wesson2026} of SN~1987A.

\begin{figure}[t!]
        \centering
        \includegraphics[width=\linewidth]{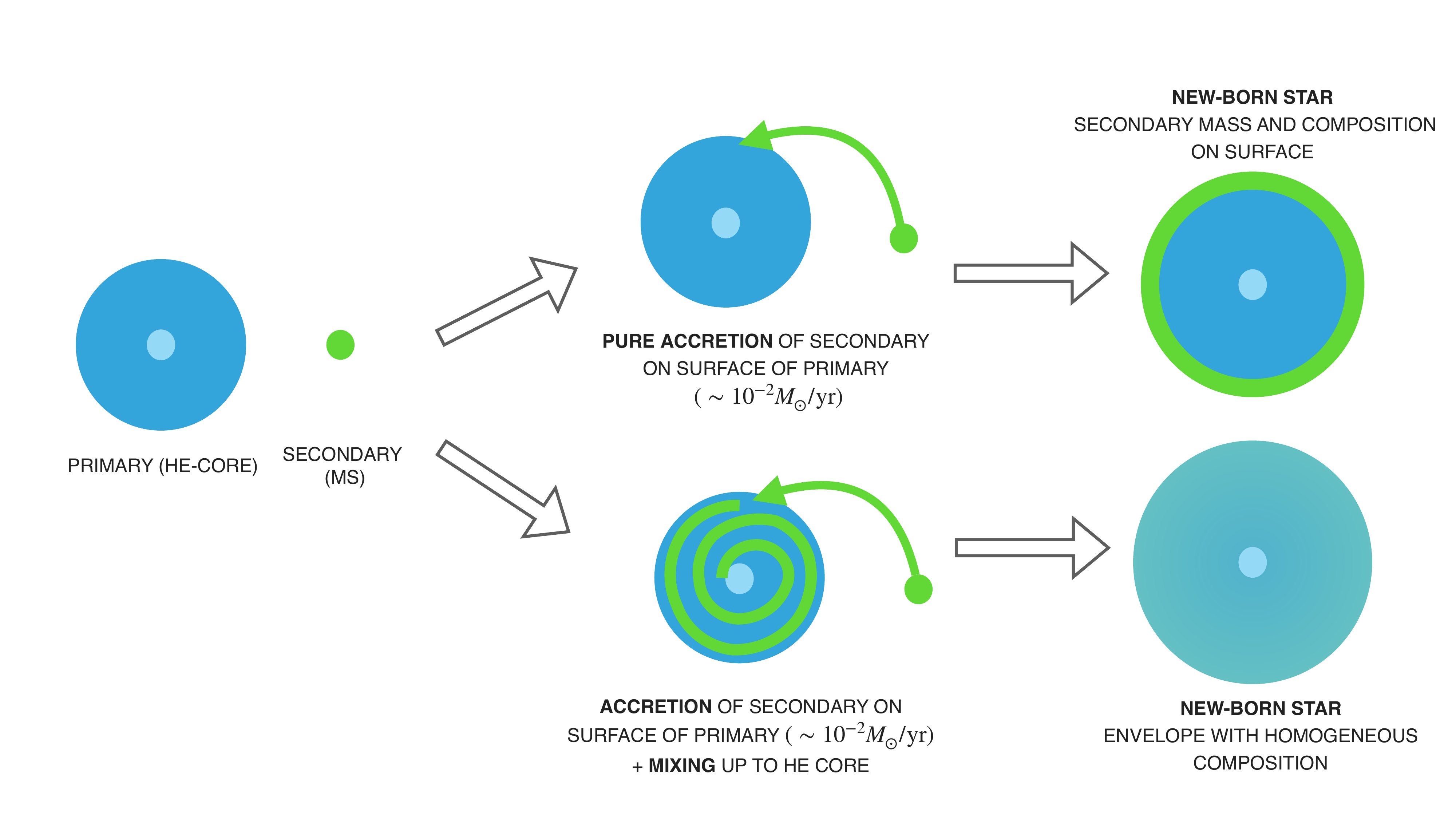}
        \caption{\textbf{Illustration of the two types of post-MS binary mergers we study in this work: pure-accretion mergers (top), where the secondary star is accreted rapidly onto the primary star, and  accretion-with-mixing mergers (bottom), where the rapidly accreted material is also mixed homogeneously in the envelope.} The immediate post-merger structure is shown from each method. In the pure-accretion case, the accreted material can  subsequently be partly mixed in the envelope due to convection resulting from the merger process or if the primary star already has a convective envelope.}
\label{fig:merger_cartoon}
\end{figure}

\begin{figure}[h!]
    \centering
\includegraphics[width=0.75\textwidth]{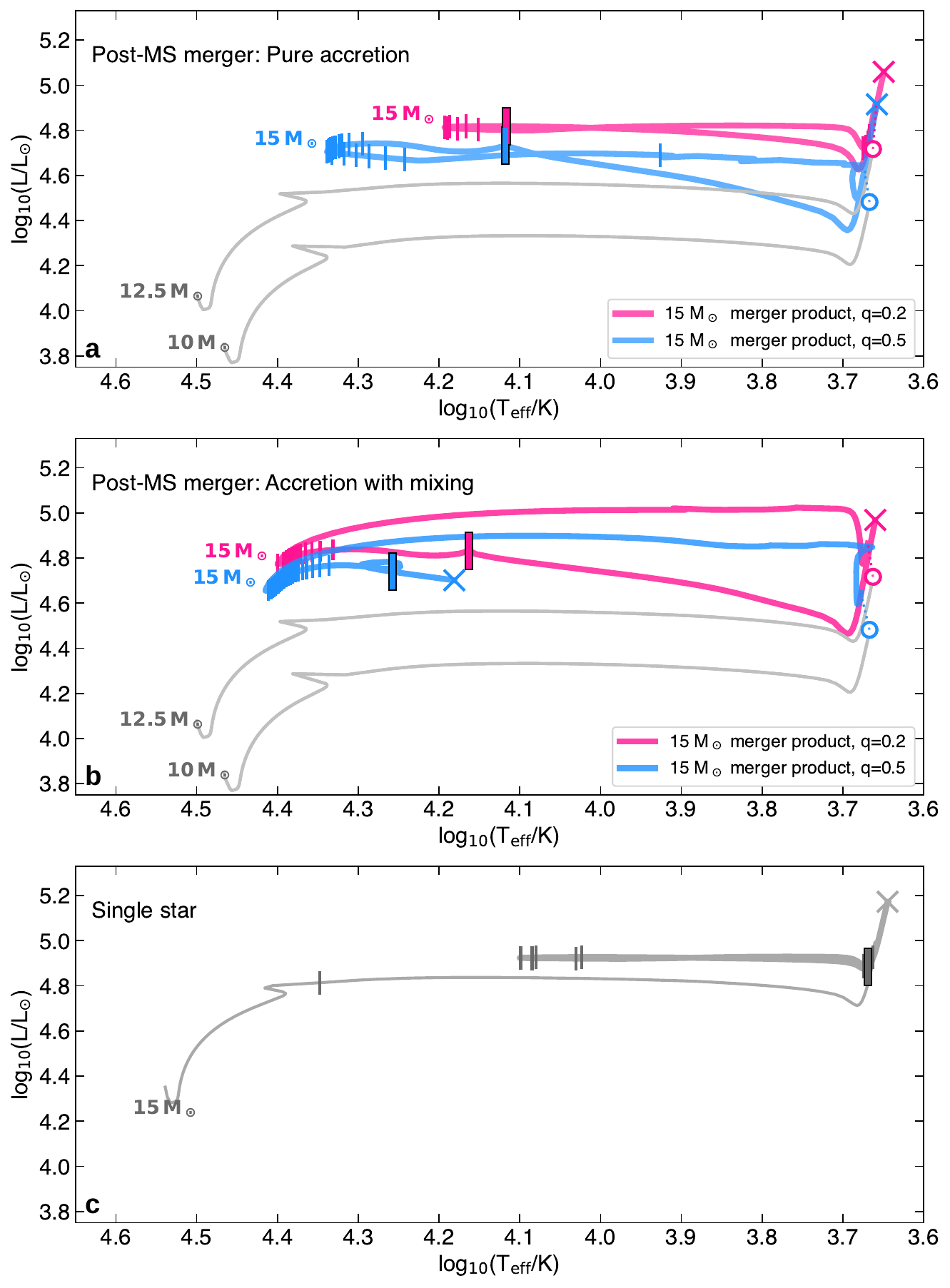}   \caption{\textbf{Evolutionary tracks of 15\Msun\,stars with  SMC metallicity in the HR diagram for:  a. products of pure-accretion mergers, b. products of accretion-with-mixing mergers, and c. single-star model (bottom).} The post-merger evolution of  binaries with two initial mass ratios ($q$), a 12.5\Msun\,   + 2.5\Msun\, system ($q=0.2$) and a 10\Msun\,  + 5\Msun\, system ($q=0.5$) are shown by thick pink and blue lines respectively. The evolution of the respective primary stars before the merger is marked by thin grey lines; their locations at merger are shown by open circles. Tick marks ($|$) indicate time intervals of 0.1 Myr during CHeB, with a large tick mark indicating the end of CHeB. Crosses indicate core carbon depletion, where the evolution of the models is terminated.}
    \label{fig:hrd_15}
\end{figure}

\begin{figure}[t]
    \centering
    \includegraphics[width=\linewidth]{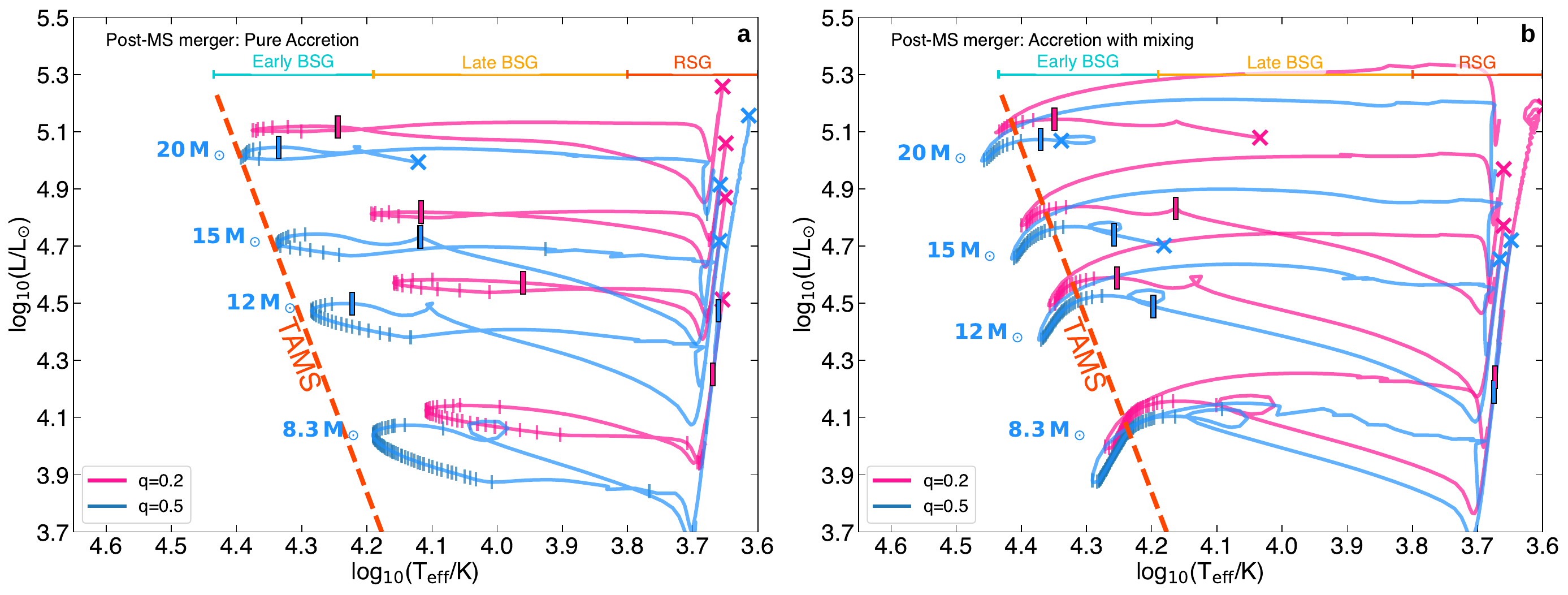}
    \caption{\textbf{Selected evolutionary tracks of SMC-metallicity post-MS merger products from a. pure-accretion mergers (left plot) and b. accretion-with-mixing mergers (right plot), for the two extreme mass ratios in our grid: $q=0.2$ (pink) and $q=0.5$ (blue).} Mass labels indicate the total initial masses of the merging binaries; mass loss of the merger product during core He burning (CHeB) is $\lesssim 0.2\Msun$ for these models. Symbols are as in Fig.~\ref{fig:hrd_15}. 
    Also marked is the empirical TAMS line (red dashed line \citep{lennon2026}). Horizontal bars mark the effective-temperature ranges corresponding to early BSGs (log\,$_{10}(T_{\rm eff}/\mathrm {K})$ $\approx 4.2$–$4.45$), late BSG  (log\,$_{10} (T_\mathrm{eff}/ \mathrm {K}) \approx3.8-4.2$), and RSGs (including yellow supergiants, log\,$_{10} (T_\mathrm{eff}/ \mathrm {K}) <3.8$) spectral classes for the SMC. }
    \label{fig:hrd_tracks}
\end{figure}



As the extent of such envelope mixing is uncertain, we consider two limiting approaches to model 1D merger products, illustrated in Fig.~\ref{fig:merger_cartoon}. In the ‘pure-accretion’ method, we rapidly accrete the secondary star onto the surface of the primary at a fixed rate of $ 10^{-2}\Msun {\rm yr}^{-1}$ and allow its envelope to adjust to the accreted mass, following previous approaches that mimic the dynamical disruption of the secondary \citep{pods1992b, vanbeveren2013, bellinger2024, schneider2024}. In the ‘accretion-with-mixing’ method, we assume that the stellar envelope is completely mixed down to the He-core boundary \citep{menon2017, menon2024} without penetrating the core. We assume no merger-induced mass loss in either method (see Methods for details on the modelling approach).



We compute a grid of post-MS merger models from binaries with total masses of $M_\mathrm{T} = 8.3-32\Msun$, including 100 pure-accretion merger products from binaries with mass ratios of $q=0.2, 0.3, 0.4, 0.5$  and 50 accretion-with-mixing merger products from binaries with $q=0.2$ and 0.5, at solar ($Z=0.0142$) and SMC ($Z=0.0021$) metallicities. These $q$ choices reflect the  evolution of the merger products from either approach, which we discuss below. The merger is initiated when the primary star has ignited core He-burning and reached a central He mass fraction of 95\%, providing a uniform baseline for our model grid. The primaries, mostly RSGs at this point, are merged with coeval MS secondary stars corresponding to the $q$ and $M_\mathrm{T}$ of a given binary (cf., Methods). Most mergers are expected to occur when the primaries cross the Hertzsprung gap [e.g., \citealp{henneco2024a, jin2025, xu2025, schurmann2025}]; the evolutionary outcomes of our RSG-merger models closely match those of Hertzsprung-gap mergers (\edfigs~\ref{fig:HRD_HG_RSG}a and b).




Figure~\ref{fig:hrd_15} juxtaposes the evolution of a 15\Msun\ star as a single star and as a product from both types of post-MS mergers. After a brief blue loop, the single-star model spends most of its core He-burning phase as an RSG, whereas the merger products remain BSGs for most of this phase. This is because a merger product inherits the He core of the primary star of the original binary, which is less massive than the He core of a single star of the same mass and massive-star models with smaller He-core to H-rich envelope mass ratios perform He-burning as more compact stars \citep{menon2017, menon2024, farrell2022, schneider2024, justham2014, braun1995, weiss1983}. Conversely,  lower mass-ratio mergers lead to redder merger products.

When we compare merger products from the same initial binary parameters computed with our two merger schemes, envelope mixing yields more compact, blue stars after thermal relaxation, even though the initial He-core masses are identical. The growth of the He core depends on how fast the H-burning shell can raise the He-mass fraction at its base. In accretion-with-mixing mergers, the mixing brings fresh hydrogen fuel to just above the core and steepens the H/He profile there (\edfig~\ref{fig:profiles}). Therefore, the shell front has to burn through more H-rich material to change the helium mass fraction above the core than in pure-accretion mergers (or single stars), due to which the He cores of accretion-with-mixing merger products grow the slowest (\edfig~\ref{fig:kipp_q0.5}). Their more He-enriched envelopes due to the mixing (\edfig~\ref{fig:profiles}) may further favour blue solutions \citep{saio1988, he2025}.

This discussion shows that, for a given mass of the merger product, the He-core mass has a vital effect on its surface temperature. Secondly, the rate at which helium is consumed in the core follows a strict mass-luminosity relation \citep{kippenhahn1990}, such that more massive He-cores burn their fuel faster and live shorter. Therefore, the core He-burning phase of merger products of a given mass lasts longer than that of a single star of the same mass (\edfig~\ref{fig:CHeB_lifetimes}).  While the core He-burning lifetimes of the outcomes from both types of mergers largely exceed that of comparable single stars, the accretion-with-mixing merger products live somewhat longer because they sustain the smallest He-core masses.

Figure~\ref{fig:hrd_tracks} shows a selection of these merger products in the HR diagram. We use the observationally-determined terminal age main sequence (TAMS) line from \citet{lennon2026} for the SMC instead of the theoretical TAMS line, which is sensitive to the mixing parameters assumed in single-star models. Using the spectral classifications from the Binarity at Low Metallicity survey (BLOeM,
\citealt{Shenar2024}), we find that the
pure-accretion merger products predominantly span both early and late BSGs while accretion-with-mixing products mainly live as early BSGs. In contrast, single-star models divide their time between RSGs and late BSGs, but not as early BSGs (see Methods and \edfig~\ref{fig:BSG_RSG_panel}).

\section{Predicted census of core-helium-burning merger products}
\label{sec:CHeB_mergers}

\begin{figure}[h!]
\centering
\includegraphics[width=0.85\linewidth]{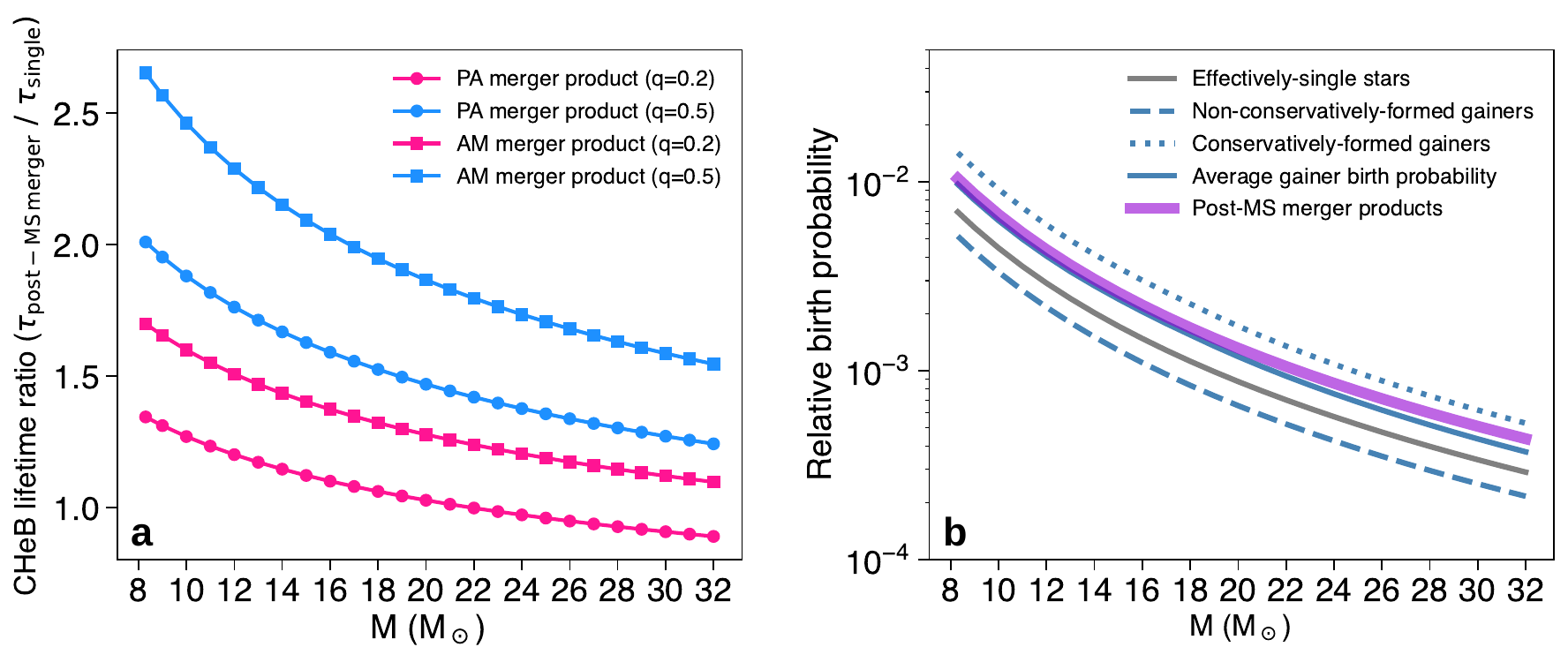}
\includegraphics[width=0.7\linewidth]{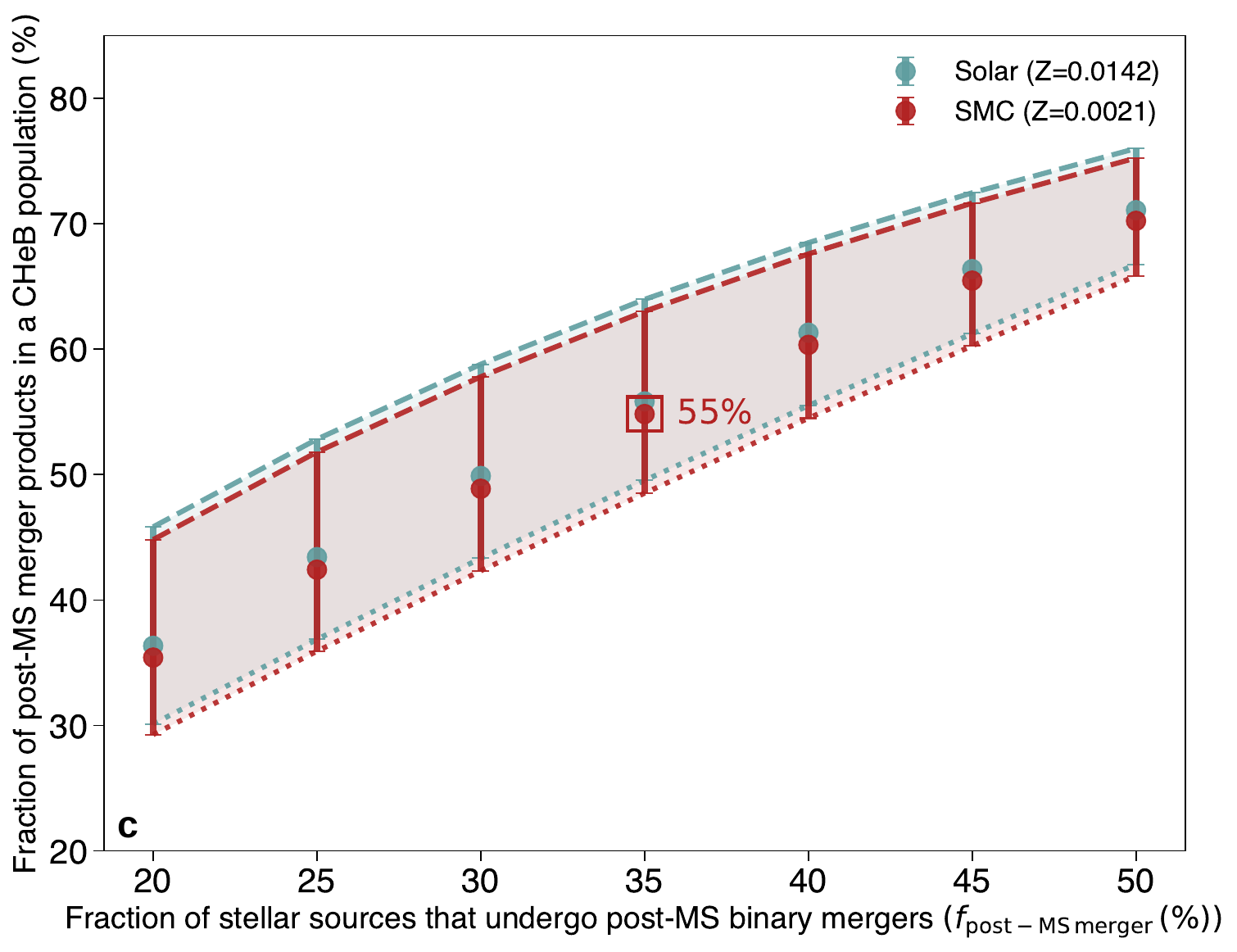}
\caption{\textbf{Ingredients for the census of core He-burning (CHeB) post-MS merger products in a population of 8.3--32\Msun\,stars:} a. CHeB lifetimes of pure-accretion (PA) and accretion-with-mixing (AM) merger products relative to single stars of the same mass, for the two extreme initial mass ratios in our grid. b. Relative birth probabilities of different population components (Eq.~\ref{eq:birth_prob}) c. Fractional contribution of post-MS merger products to a solar (cadet blue) and SMC (red) metallicity CHeB population at $f_\mathrm{post-MS\,merger}$, the fraction of all massive stars that go through a post-MS merger (see Methods for the equations). The initial fraction of effectively-single stars is held fixed at 0.30 and the mass-gainer fraction is $1 - f_{\rm post\textrm{-}MS\,merger} - 0.30$. Dashed and dotted lines are the upper and lower limits on the fraction of post-MS merger products in the population, assuming that all mass-gainers formed through fully non-conservative or fully conservative mass transfer, respectively; filled circles assume an equal contribution of gainers formed through both extremes of mass transfer. The red box marks our fiducial post-MS merger population at a value of 55\%. See Methods for a complete description of our population construction.}
\label{fig:IMF_lifetimes}
\end{figure}

While we undertake the construction of a synthetic population of core He-burning stars below, including their HR diagram positions, we first want to establish the numerical contribution of the post-MS merger products to such populations. This is useful because the result is only affected weakly by the uncertainties in the merger models. Our results depend on two essential factors which boost the number of the merger products in a population.

The first is the larger lifetime of the merger products in the core He-burning stage, compared to that of born-alone stars of the same mass. Fig.~\ref{fig:IMF_lifetimes}a shows that merger products in the considered mass range can live up to 2.7 times longer during He-burning than single-star models. As discussed above, this boost factor is a function of the mass ratio of the merging binary, as its He-core mass approaches that of single stars as the mass ratio tends to zero. The lifetime boost is also a strong function of the post-merger mass, since, like for MS stars, the mass-luminosity relation of helium stars is steeper for lower masses \citep{langer1989,kohler2015}. The smaller lifetime boost of our pure-accretion models compared to the accretion-with-mixing models occurs because the He-cores of the latter grow slower (see above).

The second boost factor relates to the stellar initial mass function (IMF), according to which less massive stars are born more often than more massive ones \citep{salpeter1955}. As the birth probability of a binary relates to that of its primary, which is less massive than the merger product, merger products may be formed more often than single stars of the same total mass. For example, a 10$\mso$+5$\mso$ binary-merger product is formed 1.7 times as often as a 15$\mso$ single star, if single and binary stars would form equally often and every such binary merges. The quantitative effect of the birth probability boost of the mergers in a population depends on the initial binary fraction, their mass ratios and the fraction of the binaries which merge. Assuming an initial single star fraction of 30\% \citep{sana2012}, and an equal fraction of mergers and mass gainers, merger products are on average formed about twice as often as single stars of the same mass (Fig.~\ref{fig:IMF_lifetimes}b, see Methods). Notably, a similar birthrate boost factor may apply to the mass gainers as well, however, for these stars it is a strong function of the mass-transfer efficiency.

We estimate the census of post-MS merger products by constructing a population model whose principal ingredients include the core He-burning durations of the models and their relative birth probabilities (see Methods for further details). Without stringent empirical constraints on the fraction of gainers from either mass-transfer type in a population, we assume that half of the stable mass-transferring binaries undergo conservative and half non-conservative mass transfer. Similarly, we assume no preference for either of our merger schemes but rather that both types of post-MS merger products can occur equally. 


Under these assumptions, if $30$--$50\%$ of all massive stars undergo post-MS mergers, their merger products make up $\approx50$--$70\%$ of the core He-burning population at both metallicities (Fig.~\ref{fig:IMF_lifetimes}c). At the canonical merger fraction of $f_{\text{post-MS merger}}=35\%$, post-MS merger products make up $55\%$ of the population. This dominance of BSG merger products is due to their elevated core He-burning lifetimes  (particularly for stars $\lessapprox 20\Msun$) and higher relative birth probabilities, which are largely independent of single-star mixing assumptions or metallicity (see Methods).  

\section{Observed census of post-MS massive stars in the SMC}
\label{sec:data}

\begin{figure}[t]
       \centering
        \includegraphics[width=0.95\linewidth]{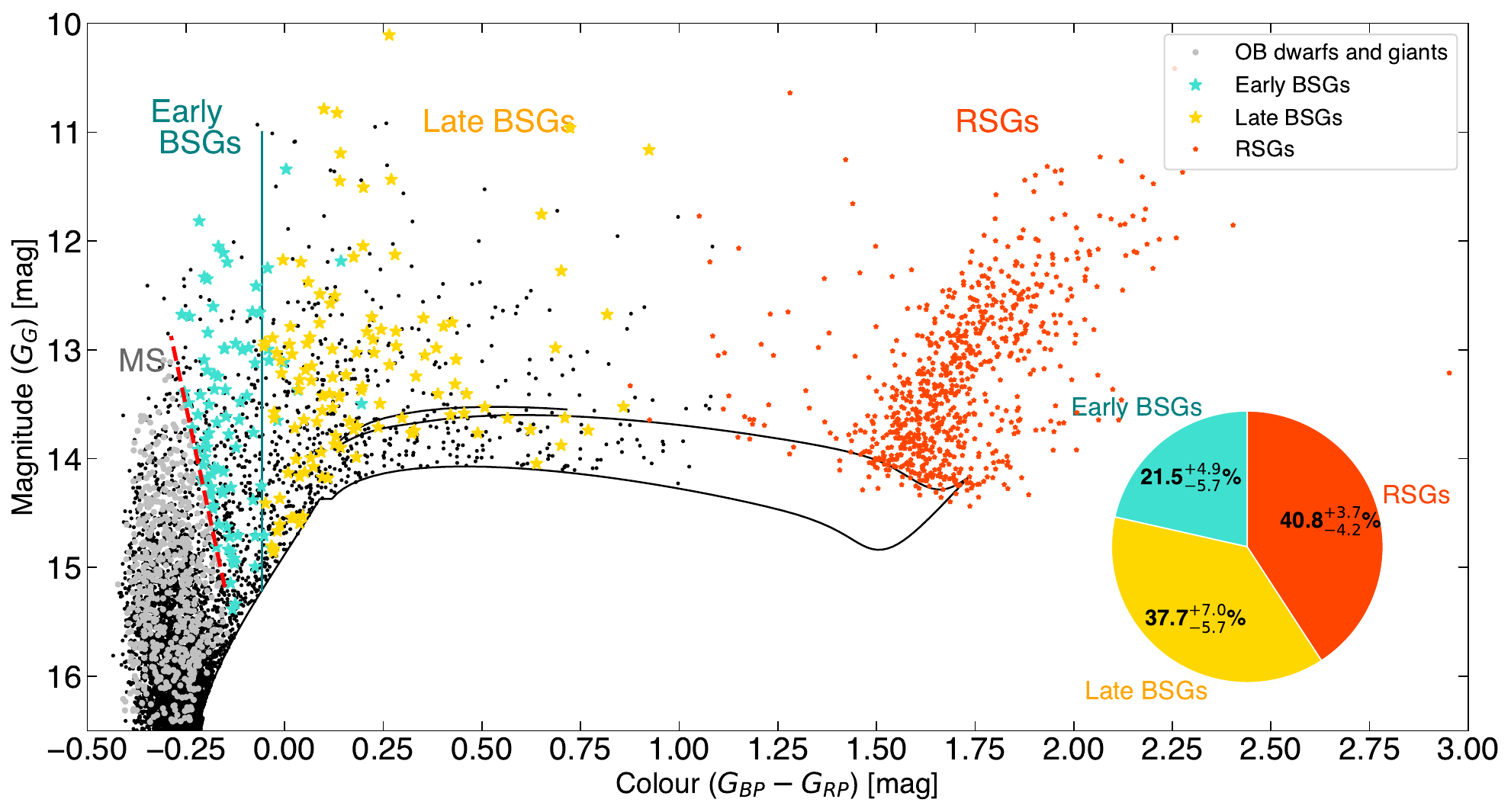}
        \caption{ \textbf{Colour magnitude diagram of the population of massive stars in the SMC from the Gaia DR3 catalogue (black dots).}  The empirical TAMS line (red-dashed line, \citealp{lennon2026}) divides the population into MS and post-MS stars. The reference evolutionary track is for a 7.94\Msun\ star \citep{schootemeijer2019}, which sets the faint limit of the BLOeM target selection \citep{Shenar2024}.  Data from the BLOeM sample are also shown: OB dwarfs and giants (grey dots, \citealt{villasenor2025}), post-MS early BSGs (teal stars, \citealt{britavskiy2025}) and late BSGs (yellow stars, \citealt{patrick2025}). The RSGs (red dots) include yellow supergiants, and are from the catalogue \citep{yang2023}; their offset from the evolutionary track is within the systematic temperature uncertainties expected for RSGs (see Methods). The inset pie chart shows the relative fractions of post-MS stars divided as per their spectral classifications with $1\sigma$ uncertainties (see Methods).}
        \label{fig:SMC_data}
\end{figure}

\begin{figure}[t!]
\centering
\includegraphics[width=0.9\linewidth]{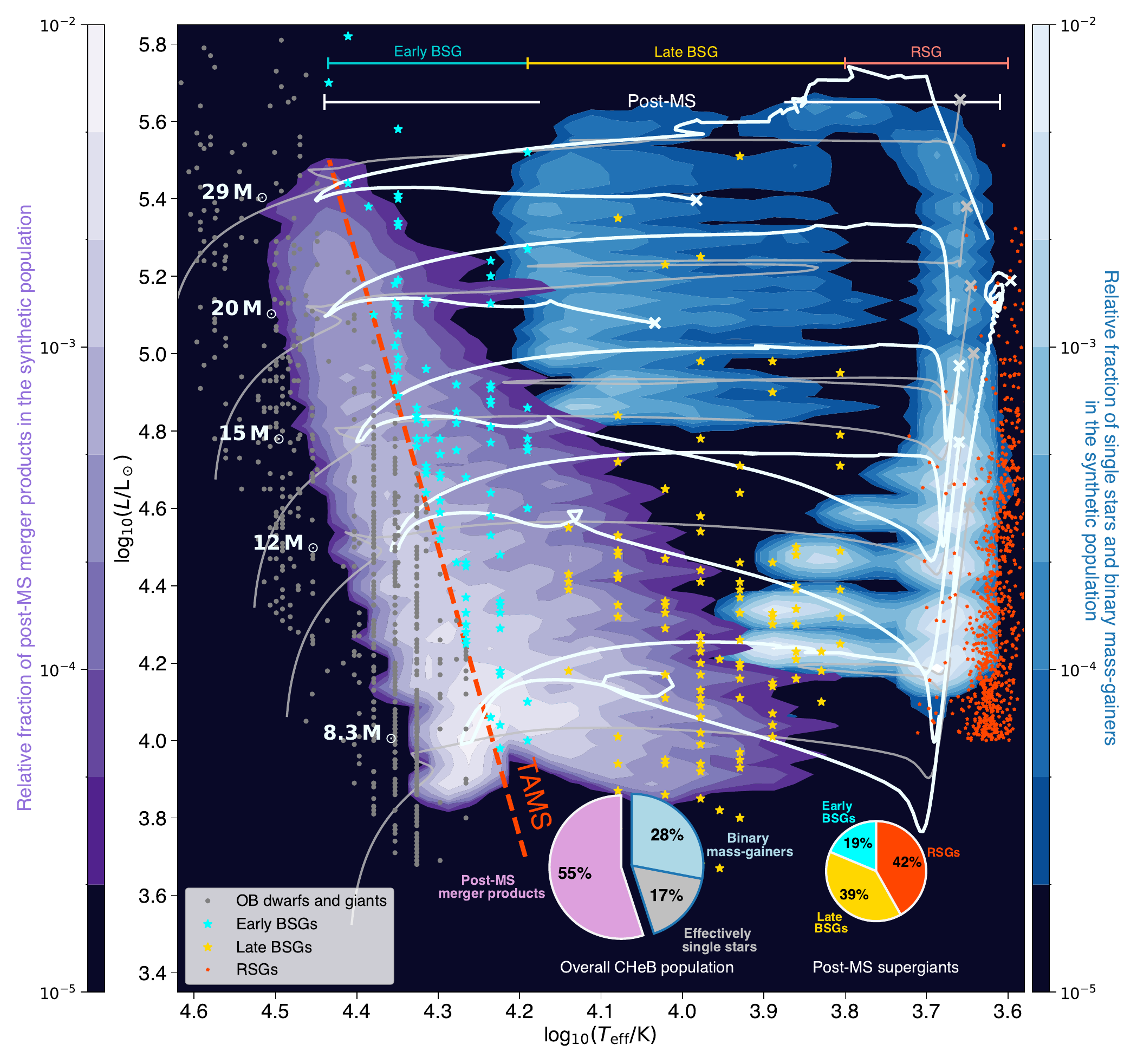}
\caption{\textbf{HR diagram showing the relative fractions of the post-MS merger products (purple colour map), and effectively single stars and binary mass-gainers (blue colour map) in our fiducial population of core He-burning (CHeB) massive stars.} The colour maps (smoothed with a Gaussian kernel) give the fraction of stars in each $0.025\times0.025$ pixel, with each model assigned a normalised statistical weight (see Methods). A pixel at $10^{-2}$ contains 1000 times more stars than at $10^{-5}$. The inset pie charts show contributions from each evolutionary channel to the overall CHeB population (including the post-merger population that overlaps with the MS), and the resultant distribution of post-MS supergiants that are cooler than the empirical TAMS line. Post-MS merger products contribute only 6\% of the RSGs (\edtab~\ref{tab:TL_split_BLOeM}) and are not plotted. For visual guidance, selected evolutionary tracks are shown for accretion-with-mixing post-MS merger products (white) and single-star models (grey). The plotted data are a subset of the complete observed population shown in Fig.~\ref{fig:SMC_data}. The RSG sample is slightly cooler than our single-star models but within the systematic uncertainties (see Methods); the number counts are independent of this offset, as we classify all supergiants with $\log_{10}(T_{\mathrm{eff}}/\mathrm{K}) < 3.8$ as RSGs.}
\label{fig:HRD_combined}
\end{figure}

To compare our synthetic population against observations, we determine the observed census of post-MS BSGs and RSGs in the SMC. Past measurements of the blue-to-red supergiant ratio ($B/R$) in the SMC have spanned $\sim0.5$ to $15$ \citep{humphreys1984, langer1995, schootemeijer2019, massey2003} due to biases in luminosity cuts, spectral-type boundaries and sample contamination. 

We minimise these  biases and further delineate the post-MS population by spectral class, by combining the homogeneous spectroscopic classifications of BLOeM, a multi-epoch VLT/FLAMES survey of 929 massive
stars in the SMC that is representative rather than complete \citep{Shenar2024}, with the photometric census of Gaia DR3 \citep{gaia2023} and the known SMC RSGs \citep{yang2023}. Applying the empirical TAMS line \citep{lennon2026} and removing OBe stars, which are largely expected to be MS stars \citep{rivinius2013}, leaves $1924 \pm 129$ post-MS massive stars. Fig.~\ref{fig:SMC_data} shows the resulting colour-magnitude diagram. Translating the BLOeM classifications into Gaia passbands divides this population into $N_{\rm early\,BSG} = 413^{+82}_{-101}$, $N_{\rm late\,BSG} = 726^{+149}_{-114}$ and $N_{\rm RSG} = 785 \pm 125$, giving $B/R = 1.45^{+0.28}_{-0.20}$. We detail our sample selection and the uncertainties in our supergiant numbers in Methods. 

By a first comparison, the observed BSG fraction of 59.2\% and our population prediction agree favourably. Despite the predicted effective temperatures of the merger products being less certain than their numbers, we improve this comparison by constructing a synthetic population of core He-burning stars below.

\section{Fiducial population of core He-burning massive stars}

\label{sec:pop_synth}

 As RSGs are predominantly contributed by mass gainers and effectively single stars and mergers mainly produce BSGs, the $B/R$ value increases as the massive-star merger fraction, $f_{\text{post-MS merger}}$, increases. Across our considered range of $f_{\text{post-MS merger}}$, only populations with both types of merger products can simultaneously reproduce the observed $B/R$ and supergiant fractions within their  $1\sigma$ uncertainties (\edfig~\ref{fig:panel_population}); an equal mixture of both merger types does so when post-MS merger products constitute $\approx50$--$65\%$ of the core He-burning population, 
even when the mass-gainers are formed either through only conservative or only non-conservative mass transfer.

Assuming canonical evolutionary-channel fractions ($f_{\rm effectively-single} = 30\%$, $f_{\rm gainer} = 35\%$ and $f_{\text{post-MS merger}} = 35\%$) and an equal fraction of both types of mass-gainers and post-MS mergers, our synthetic population results in a $B/R$ of $\approx 1.40$, which closely agrees with its observed value (Fig.~\ref{fig:HRD_combined}). 
In this fiducial population, post-MS merger products dominate the core He-burning census across masses (\edfig~\ref{fig:Stacked_population}) with early BSGs almost solely from mergers, while late BSGs originate in nearly equal parts from mergers, and the combined population of mass-gainers and effectively single stars  (\edtab~\ref{tab:TL_split_BLOeM}).
 A population built with different single-star models than ours may require choosing different proportions of the two merger types for the fiducial population. This choice, however, does not greatly affect the total post-MS merger  contribution to the core He-burning census, which mainly depends on $f_{\text{post-MS merger}}$ (\edfig~\ref{fig:panel_population}). Even so, we find that over the wide range of single-star mixing physics that we explore, early BSGs remain the exclusive domain of post-MS mergers (see Methods).

About $24\%$ of the fiducial population, almost entirely made of accretion-with-mixing merger products (\edtab~\ref{tab:TL_split_BLOeM}), overlaps with the MS region. Some observed MS stars may therefore be core He-burning merger products. The large fraction of post-MS merger products in a core He-burning population is also consistent with the high numbers of apparently single BSGs observed in the SMC: $80$--$90\%$ among late BSGs \citep{patrick2025} and $60$--$70\%$ among early BSGs \citep{britavskiy2025},  the latter spanning both sides of the empirical TAMS line. 

At solar metallicity, our accretion-with-mixing merger models persistently produce BSGs. Their locations in the HR diagram (\edfig~\ref{fig:hrd_mergers_solar}) are consistent with post-MS Galactic B2--B5 supergiants \citep{sciarini2026}, most of  which are also apparently single stars \citep{deburgos2025}. On the other hand, pure-accretion mergers contribute more significantly to the RSG population than at SMC metallicity (see Methods, see also \citealt{schneider2024}). Quantifying the role of mergers in shaping Galactic stellar populations will require a homogeneous and complete census of their post-MS massive stars, similar to our own for the SMC.

Our synthetic population is subject to several uncertainties, such as the rejuvenation in mass-gainers, rotationally-limited accretion, or the contribution of lower mass-ratio mergers to core He-burning RSGs. We discuss these in Methods.

\section{Outlook}
\label{sec:discussion}
We find that the majority of core He-burning massive stars are products of stellar mergers, even with conservative initial binary and binary-merger fractions. This occurs due to their enhanced birth probabilities and longevity compared to single stars of the same mass, largely independently of the merger prescription. Their consideration in population studies of massive post-main-sequence stars appears thus mandatory. For example, the observed blue-to-red supergiant number ratio in galaxies has often been interpreted with the help of massive single-star models [e.g., \citealp{langer1995, maeder2001, eggenberger2002, schootemeijer2019}]. A reanalysis of the same data with models that include mergers may lead to very different results, particularly for B0-B3 supergiants. Remarkably, we find the dominance of post-MS merger products to be largely robust against metallicity and mixing parameters such as core overshooting, unlike single-star models which are sensitive to these factors. 

Similarly, conclusions from the study of the surface abundances of massive supergiant stars would be stronger when merger products are included in the considered progenitor paths. While the mixing processes in the merger products are yet uncertain, their abundance patterns are likely to be distinguishable from those produced by other evolutionary channels \citep{menon2017, menon2024, jin2026}.


The rate of massive star mergers is expected to be roughly one-third of the rate at which
massive stars are born [e.g., \citealp{schurmann2024,xu2025,jin2025,marchant2017}]. Such mergers are thus commonplace, and the observations of Luminous Red Novae offer a promising way to constrain the merger physics and occurrence rate \citep{schneider2026,blagorodnova2026}. Furthermore, \citet{ercolino2026} predict that $\sim30\%$ of all core-collapse supernovae originate from mergers, comparable to the merger rate itself. The differences in their internal structure and envelope composition compared to single stars may transpose to differences in the supernova properties \citep{menon2017, mannes2026}, as exquisitely demonstrated by SN\,1987A \citep{menon2019, moriya2024}.  

 With the Rubin-LSST survey underway, supernova studies hold a large potential to provide strong constraints for the physics of stellar mergers. The upcoming One Thousand and One Magellanic Fields (1001MC) survey \citep{2019Msngr.175...54C} and WEAVE survey of the Milky Way \citep{weave2024} will provide a large, homogeneous spectroscopic dataset of massive stars, enabling more stringent tests on our population predictions, including their chemical abundances which will help recognise merger products and constrain their mixing physics. Asteroseismology from PLATO will independently verify the core-envelope structures of our models \citep{bellinger2024, henneco2024b, ma2024}. With these survey databases, we can map how massive-star mergers impact the high-redshift galaxies observed by JWST, galactic chemical enrichment, and the demographics of core-collapse supernovae across cosmic time.



\section{Methods}
\label{sec:methods}
\subsection{Models}
\label{app:comp_methods}
We use the state-of-the-art, 1D stellar-evolution code \texttt{MESA} v.\,24.08.1 \citep{paxton2011, paxton2013, paxton2015, paxton2018, paxton2019, jermyn2023} to compute our grids of models. For the  initial chemical composition, we use the  mixtures from \citet{brott2011a}: solar metallicity (Solar; $X_\mathrm{H}=0.7155$, $X_\mathrm{He}=0.2703$, $Z=0.0142$)
and the Small Magellanic Cloud (SMC; $X_\mathrm{H}=0.7464$, $X_\mathrm{He}=0.2515$, $Z=0.0021$).
All models in this work are evolved until the depletion of carbon in the core ($X_\mathrm{C,core}=10^{-4}$).  

\subsubsection{Single-star models}
\label{app:single-star models}

We compute our fiducial grid of 25 single-star models at SMC metallicity with initial
masses of $M_\mathrm{i} = 8.3, 9, 10,\dots,32$\,\Msun\, and the following initial
parameters: an initial rotational velocity of $v_\mathrm{initial}=200$\,km\,s$^{-1}$,
close to the mean equatorial velocity of $\approx186$\,km\,s$^{-1}$ implied by the mean
$v\sin i$ of SMC single stars below $25\,\Msun$ \citep{hunter2008}, after correcting for
random inclination. We adopt a conventional rotational mixing efficiency of $f_\mathrm{c}=1/30$ and an efficiency parameter of $f_\mu=0.1$ against molecular weight gradients \citep{heger2000a}.

Convection is treated using the Ledoux criterion, along  with the \texttt{use\_superad\_reduction} condition in \texttt{MESA} which is enabled for superadiabatic convection \citep{jermyn2023} and allows for a smoother evolution towards core carbon depletion. For hot stars we use the mass-loss recipe from \citet{vink2001}. For cooler stars, we adopt the larger of the mass-loss rates predicted by \citet{vink2001} and \citet{nieu1990}. In the hot regime our prescription depends on the surface hydrogen abundance: the \citet{vink2001} rates are used for $X>0.7$, the \citet{hamann1995} Wolf–Rayet rates (reduced by a factor of 10) for $X<0.4$, and a linear interpolation between these two prescriptions for intermediate surface hydrogen abundances ($0.4<X<0.7$). The nuclear reaction network initially employs the basic network during the main-sequence phase and is subsequently extended to include $\alpha$-capture chains at later evolutionary stages using the \texttt{approx21} network.

For the synthetic populations in this work, we use the following single-star mixing-parameter efficiencies: for core overshooting ($\alpha_\mathrm{ov} = 0.335$), semiconvection ($\alpha_\mathrm{sc} = 100$) and mixing length ($\alpha_\mathrm{MLT} = 2.7$). We discuss our motivation for the choices of these mixing parameters below.  

\begin{extendeddata}
\centering
\includegraphics[width=0.8\linewidth]
{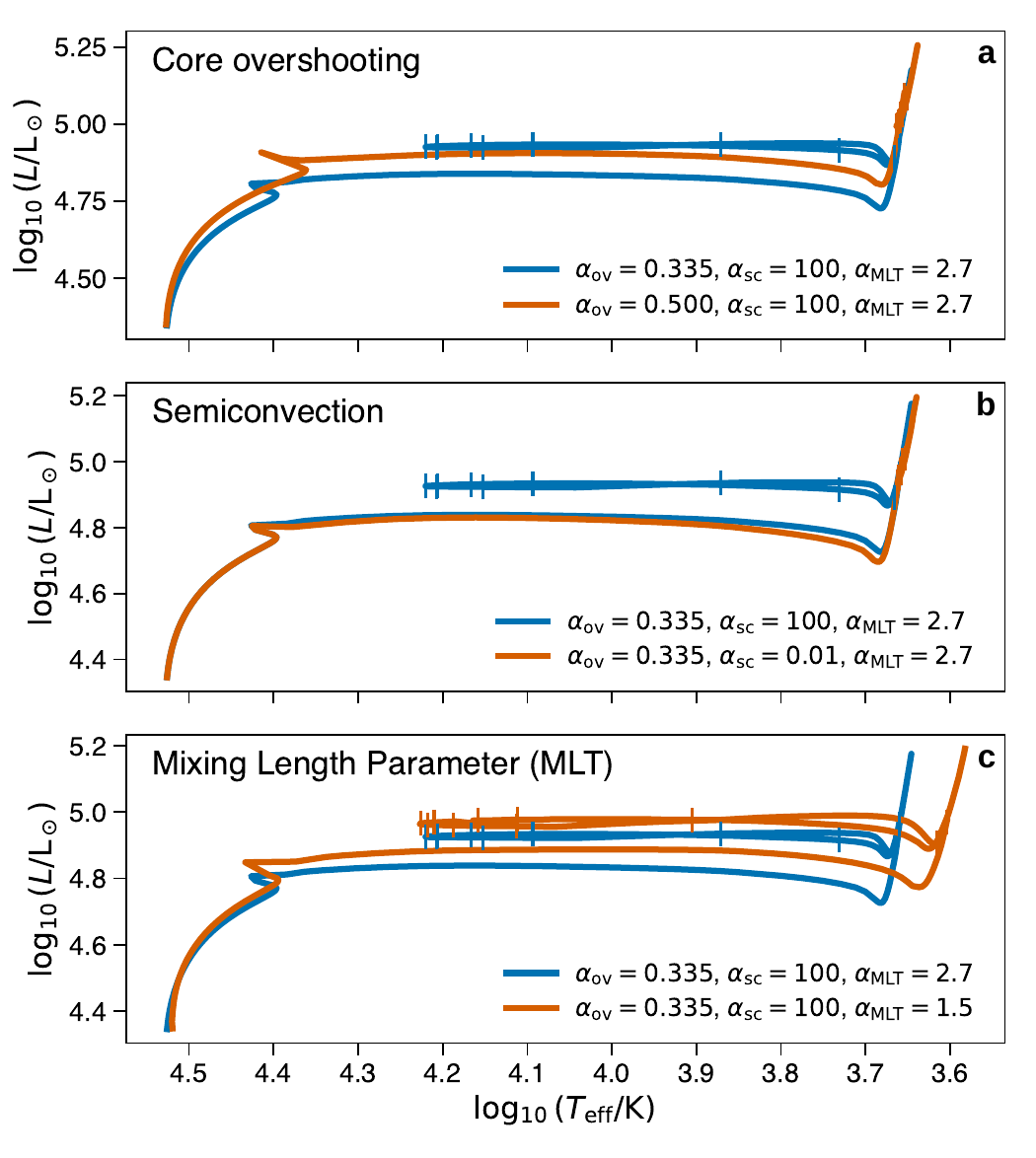}
\caption{\textbf{Evolutionary tracks of 15\Msun\, single-star models at different mixing parameter efficiencies for core overshooting ($\alpha_\mathrm{ov}$), semiconvection ($\alpha_\mathrm{sc}$) and mixing length parameter (MLT)  ($\alpha_\mathrm{MLT}$).}}
\label{fig:HRD_single_stars}
\end{extendeddata}

We examine the evolution of our single-star models over a range of mixing-parameter efficiencies, including those of convective core overshooting, semiconvection, and the mixing-length parameter (\edfig~\ref{fig:HRD_single_stars}), using values in widely used public population-synthesis and evolutionary track databases such as \texttt{PARSEC} \citep{nguyen2025}, \texttt{GENEC} \citep{eggenberger2021}, \texttt{MIST} \citep{choi2016}, \texttt{FRANEC} \citep{limongi2018} and \texttt{POSYDON} \citep{andrews2025} as well as more focused studies \citep{brott2011b, schootemeijer2019, higgins2020, gilkis2025, romagnolo2026_2}. We adopt the combination of these mixing parameter efficiencies that produces the most extended core He-burning blue loops, and therefore maximise the single-star contribution to the BSG region of the HR diagram. This choice is deliberately conservative so that the contribution we infer from our binary-merger products is a lower limit.


The core overshooting efficiency, which determines the extent to which convective mixing penetrates beyond the boundary of the convective core, spans $\alpha_\mathrm{ov}=0.335$--$0.500$ pressure scale heights in the works mentioned above, although values of up to $\approx1.3$ have been inferred from the apsidal motion of a massive binary system \citep{rosu2026}. Increasing $\alpha_\mathrm{ov}$ widens the MS  and shortens the blue loops, so that fewer models sustain the BSG phase during core He burning and those that do spend less time there (\edfig~\ref{fig:HRD_single_stars}a). The semiconvection efficiency, which determines the rate of diffusive mixing across regions stabilised by a molecular-weight gradient, is varied over $\alpha_\mathrm{sc} = 0.01$--$100$; increasing $\alpha_\mathrm{sc}$ extends the blue loops (see \edfig~\ref{fig:HRD_single_stars}b and also \citealt{schootemeijer2019}). The two mixing effects act in opposition, and the combination of low core-overshooting and high semiconvection efficiency is the most favourable for extending blue loops towards hotter effective temperatures and their duration during core He burning.

Varying the mixing-length parameter $\alpha_\mathrm{MLT}$ between 1.5 and 2.7 predominantly affects the location and slope of the RSG branch in the HR diagram (\edfig~\ref{fig:HRD_single_stars}c). We adopt $\alpha_\mathrm{MLT} = 2.7$, which is  within the range of  $\alpha_\mathrm{MLT} \approx 2$--$3$ inferred from the colour evolution of Type II-P supernovae and observed RSG temperatures  \citep{dessart2013, chun2018} and close to $\alpha_\mathrm{MLT} \approx 3$--$4$ predicted by 3D radiation-hydrodynamic simulations of RSG envelopes \citep{goldberg2022a}. This choice in $\alpha_\mathrm{MLT}$ also minimises numerical convergence issues in our models.

While the $B/R$ value can be matched by fine-tuning the above mixing physics, as has been demonstrated before \citep[e.g.,][]{maeder2001, langer1995, eggenberger2002, schootemeijer2019}, single-star models can only produce RSGs and late BSGs across the mixing efficiencies we explore --- they are not found to produce core He-burning early BSGs, consistent with previous studies \citep[e.g.,][]{tuchman1990, langer1995, schaerer1998}.

Like most models of binary mass-gainers in current literature, we have adopted the ansatz that gainers resemble single-star models after the mass-transfer phase. This occurs under specific conditions: when the added mass causes their convective cores to grow by ingesting hydrogen, so that the star rejuvenates and its core-to-envelope structure adjusts to that of a single star of the same mass \citep{braun1995, hurley2002, langer2020, renzo2023}. If accretion is rotationally limited, the transferred material carries high specific angular momentum and spins the gainer up to critical rotation, where the effective gravity at the equator vanishes and further material can no longer be bound \citep{packet1981}. The excess angular momentum is then removed through a rotationally enhanced wind \citep{langer1997}, carrying away most of the transferred mass. Thus, the gainer remains close to its pre-interaction structure \citep{wang2020, andrews2025, xu2025}.  Other physics choices can change this outcome: by adopting a highly inefficient semiconvection, complete rejuvenation could be prevented in single-star models \citep{braun1995, xu2025_2,renzo2021}. Efficient tides in short-period binaries can spin the gainer down before it reaches critical rotation \citep{sen2023, sen2026} and allow the gainer to undergo significant mass accretion \citep{lechien}. In both these cases, the mass gainers may also contribute to the BSG population.

\subsubsection{Post-MS merger models}
\label{app:merger-models}

\begin{extendeddatasideways}
    \centering
\includegraphics[width=\linewidth, height=0.6\textheight, keepaspectratio=true]{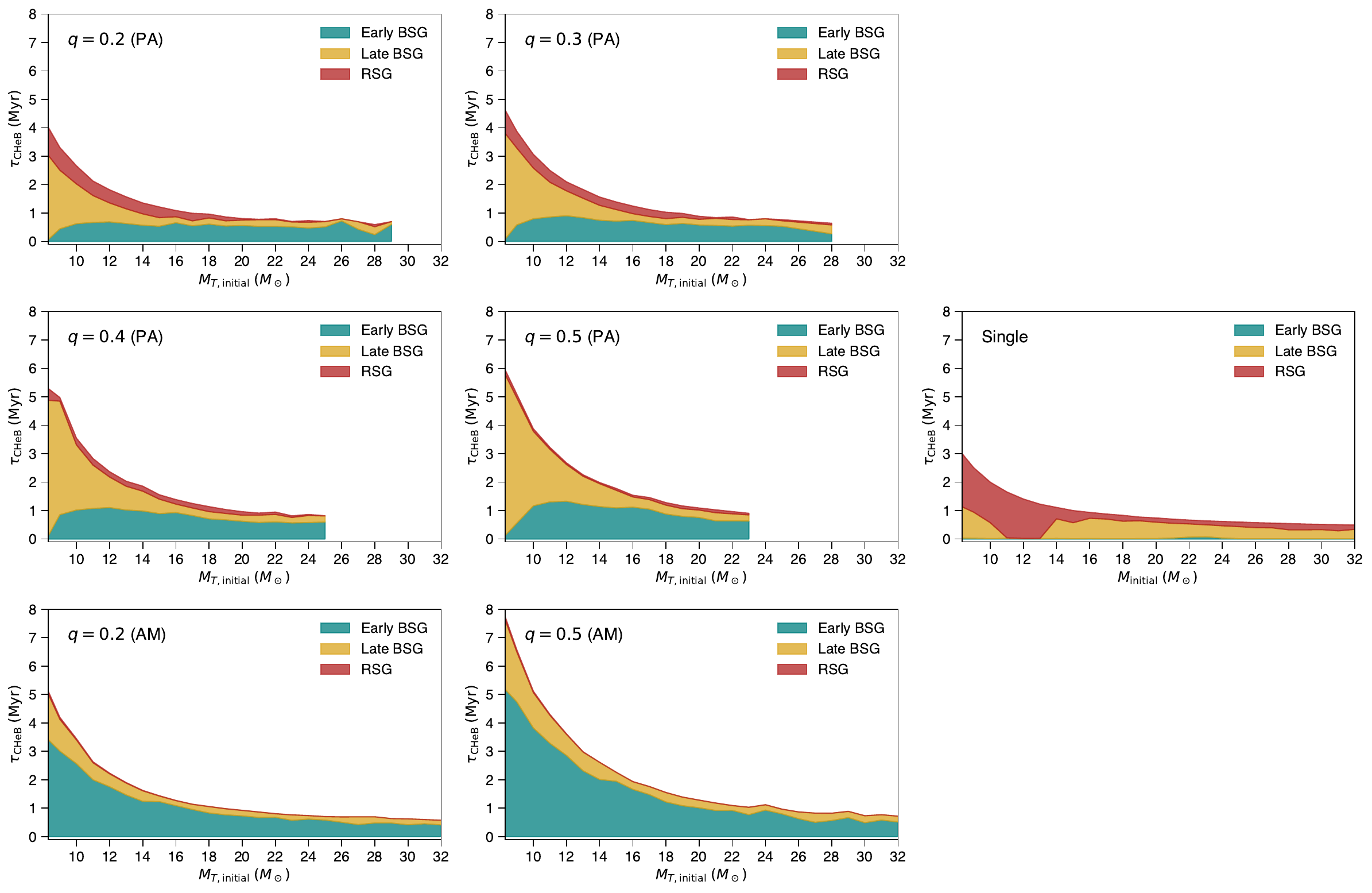}
   \caption{\textbf{Lifetimes of early BSGs, late BSGs and RSGs from our model grid of pure-accretion (PA) mergers, accretion-with-mixing (AM) mergers, and single stars used to construct the SMC synthetic population in Fig.~\ref{fig:HRD_combined}.}}
    \label{fig:BSG_RSG_panel}
\end{extendeddatasideways}

\begin{extendeddatasideways}
    \centering
\includegraphics[width=\linewidth, height=0.55\textheight, keepaspectratio=false]{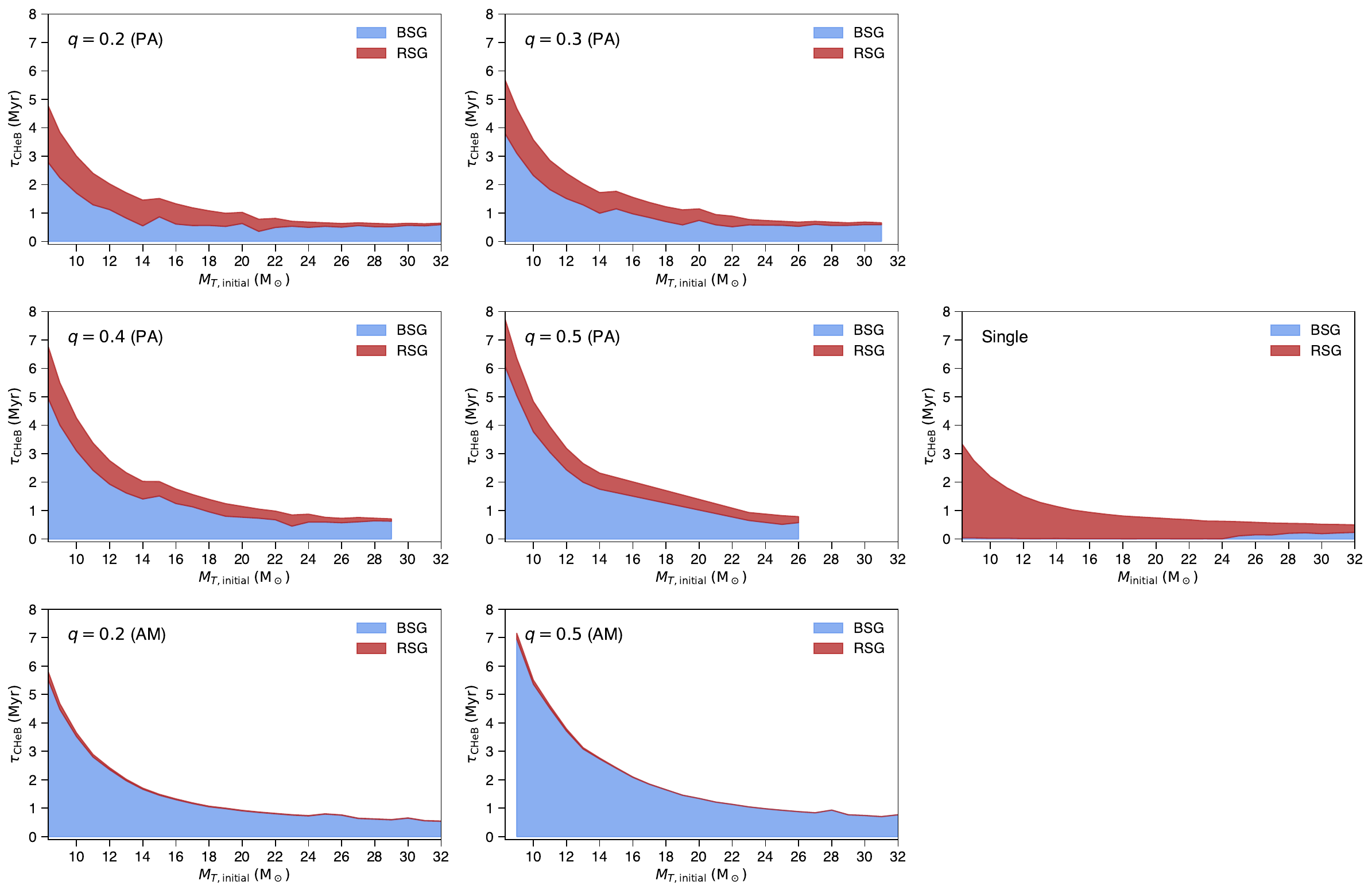}
  \caption{\textbf{Lifetimes of core He-burning BSG and RSG phases of all models in our solar-metallicity grid of mergers (PA: pure accretion, AM: accretion-with-mixing), and single stars.} We classify the RSGs in the solar grid the same as the SMC population (log$_\mathrm{10}{(T_\mathrm{eff}/\mathrm{K})\leq}3.8$) and stars hotter than this limit as BSGs.} 
    \label{fig:BSG_RSG_panel_solar}
\end{extendeddatasideways}


Our grid of merger models spans total binary masses of $M_1+M_2 \equiv M_\mathrm{T} = 8.3$--$32\Msun$. For the pure-accretion set, we compute 100 models with initial mass ratios of $q=M_2/M_1=0.2,0.3,0.4,0.5$ and 50 models for the accretion-with-mixing merger set, computed only for the two extremes $q=0.2$ and $0.5$, as their core He-burning locations on the HR diagram are roughly similar (see Fig.~\ref{fig:hrd_tracks}). 
We adopt initial rotational velocities of $0.2\,v_\mathrm{crit}$ ($\approx120$--$130$\,km\,s$^{-1}$) for the primary and secondary stars of the merger grid, comparable to the mean equatorial velocity of $\approx137$\,km\,s$^{-1}$ measured in SMC main-sequence binaries \citep{hunter2008}.

\begin{extendeddata}
 \centering
  \makebox[\textwidth][c]{\includegraphics[width=1.2\textwidth]{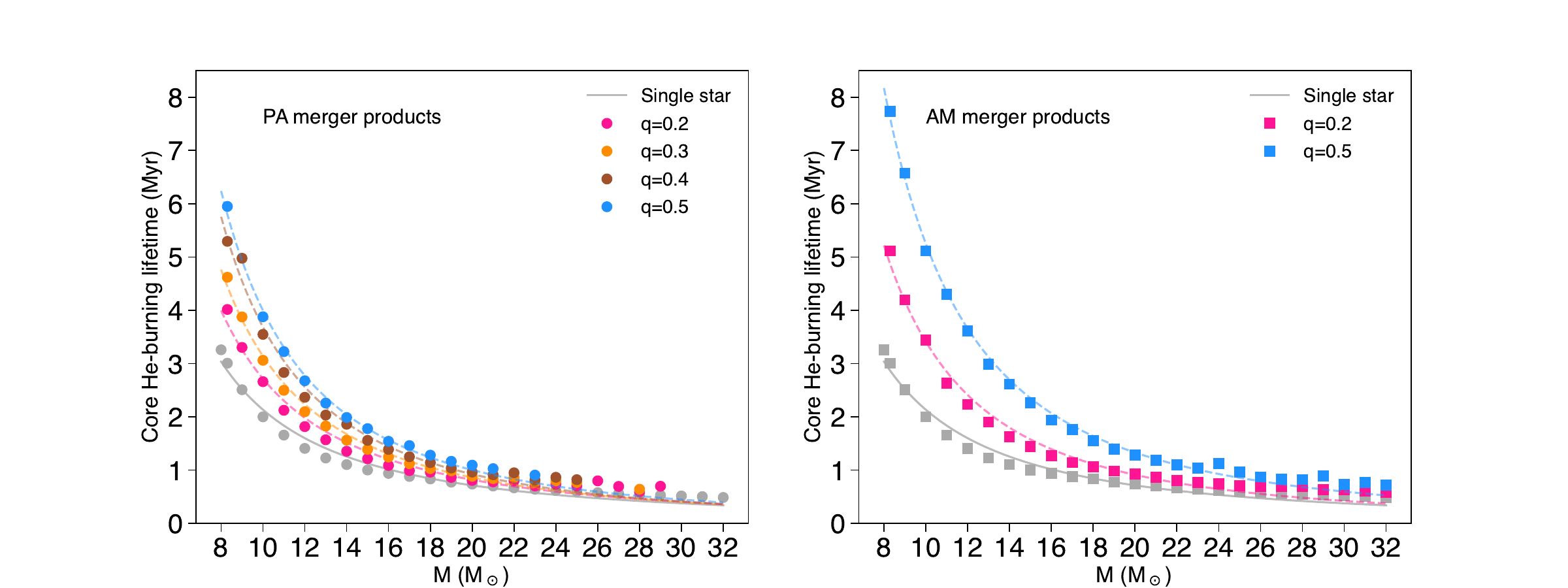}}  \caption{\textbf{Core He-burning (CHeB) lifetimes of our pure-accretion (PA) and accretion-with-mixing (AM) merger products from our SMC grid.} Markers are the converged models and dashed lines are power-law fits in mass at each $q$, which we use to fill in the missing models. Extrapolating the PA fits to lower $q$, the lifetimes approach those of single stars at $q\approx0.05$--$0.1$. For AM mergers, no feasible post-MS merger solution matches the single-star models, that is, they produce BSGs even at very low mass ratios.}
  \label{fig:CHeB_lifetimes}
\end{extendeddata}

For a given $M_\mathrm{T}$ and $q$, we take a primary star that has depleted 5\% of its central He mass fraction, i.e., one that has robustly begun core He burning. We evolve the secondary separately as a single star up to the age of the primary-star model at merger and mass-average its composition profile to obtain the composition of the accreted material.  We accrete this composition-averaged mass of the secondary onto the primary at a rate of $0.01\,\Msun\,\mathrm{yr}^{-1}$ with the same entropy and angular momentum as its surface. At this rapid accretion rate, the primary is driven out of thermal equilibrium and responds by inflating to an RSG.  We do not consider the angular momentum injected by the secondary as it spirals in through the common envelope nor the envelope mass loss triggered by the deposition of this angular momentum. Stellar winds are switched off for the duration of the merger. Once the full mass of the secondary has been transferred, we switch off the accretion rate. As the primary had inflated to an RSG during the merger, its envelope is convective and the accreted material is mixed down to the convective boundary. The merger product relaxes to its new configuration over a thermal timescale and evolves onwards with the single-star physics parameters of its progenitors.  

In the accretion-with-mixing merger, we simultaneously mix the accreted secondary mass just up to the boundary of the He core mass. This is achieved by incorporating a custom routine from \citet{menon2024} in \texttt{run\_star\_extras} of \texttt{MESA}. This routine defines a mixing front in mass coordinate beginning at the outer boundary of the He core, taken as the mass coordinate at which the hydrogen mass fraction falls to $10^{-4}$, and advances outwards to the stellar surface at a constant speed set by the timescale of the accretion of the secondary mass.  At every time-step the routine locates the current position of the front and replaces the abundances of every mesh zone between the He-core boundary and the front with their mass-weighted means, so that each isotope is assigned a single mass fraction across the swept region rather than being relaxed towards it diffusively. The front does not penetrate the He core. The contrast with the pure-accretion merger is therefore in how far the accreted material reaches into the convective envelope of the merger product if it puffs up into an RSG before relaxing to a BSG, whereas here the entire envelope above the He core is homogenised by construction. By the end of the merger, the resultant star in the accretion-with-mixing case has a chemically homogeneous envelope.

 Independent of $q$ or metallicity, accretion-with-mixing merger products hardly produce core He-burning RSGs. However, pure-accretion merger products from binaries with  $q\lesssim0.1$ may approach single-star models as evidenced by their  lifetime curves in \edfig ~\ref{fig:CHeB_lifetimes} or at solar metallicity \citep{schneider2024} and become sources of core He-burning RSGs, which are not included in our population setup.

Of the 100 pure-accretion merger models at SMC metallicity, 27 did not converge through core He burning. All but one of these have $M_{\rm T} \geq 22\,\Msun$, where the birth probabilities are low and the lifetimes short; the exception is the 9\,\Msun\ model with $q=0.5$. All accretion-with-mixing models converged. We find that interpolating the core He-burning lifetimes of the missing models with a power law in mass changes the total merger contribution by less than one percentage point.

Our models do not include the effects of shock heating expected during such mergers --- these effects are not expected to have  significant effects for the post-merger evolution \citep{heller2025}. As in most previous 1D merger studies, we ignore any mass loss which may be induced by the merger process. This assumption is also justified by the fact that the majority of post-MS mergers are expected to be initiated by primaries with tightly bound envelopes, and to eject only a few $0.1\,\Msun$ of the envelope \citep{chatzopoulos2020, shiber2024}. We discuss merger-induced mass loss further below.

\begin{extendeddata}
    \centering
    \includegraphics[width=0.65\linewidth]{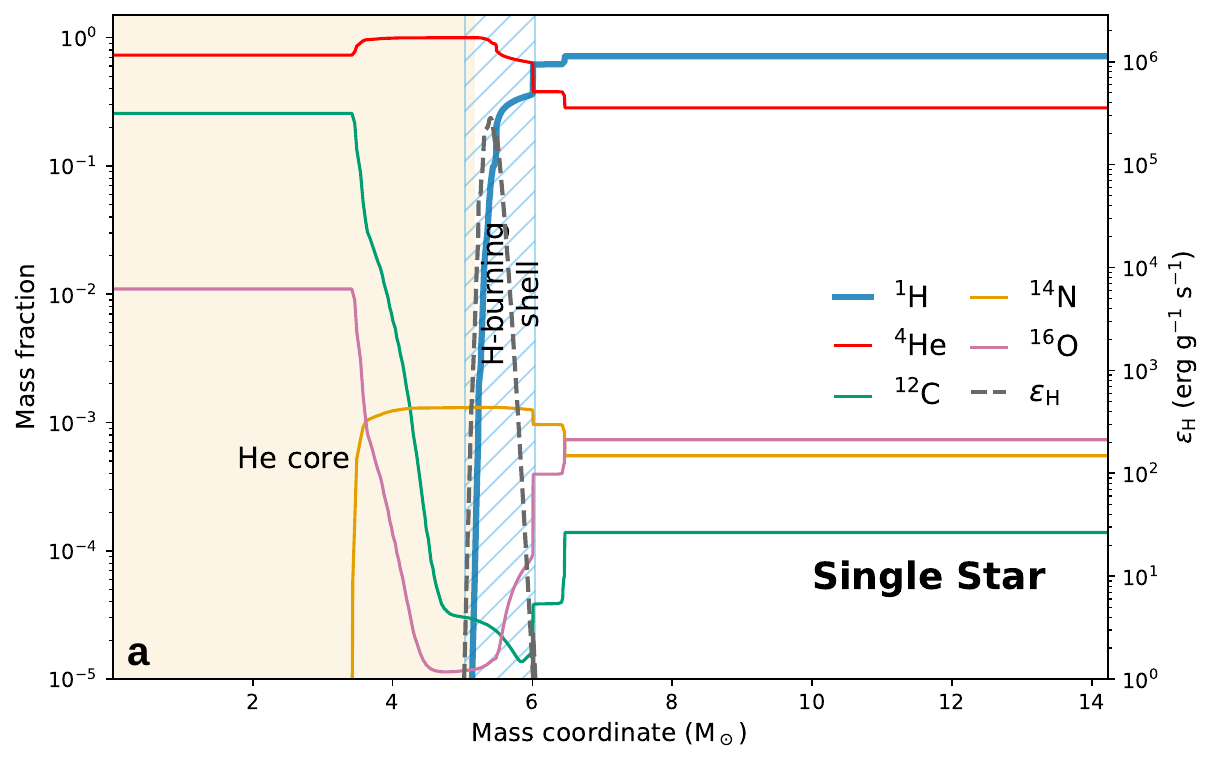}
    \includegraphics[width=0.65\linewidth]{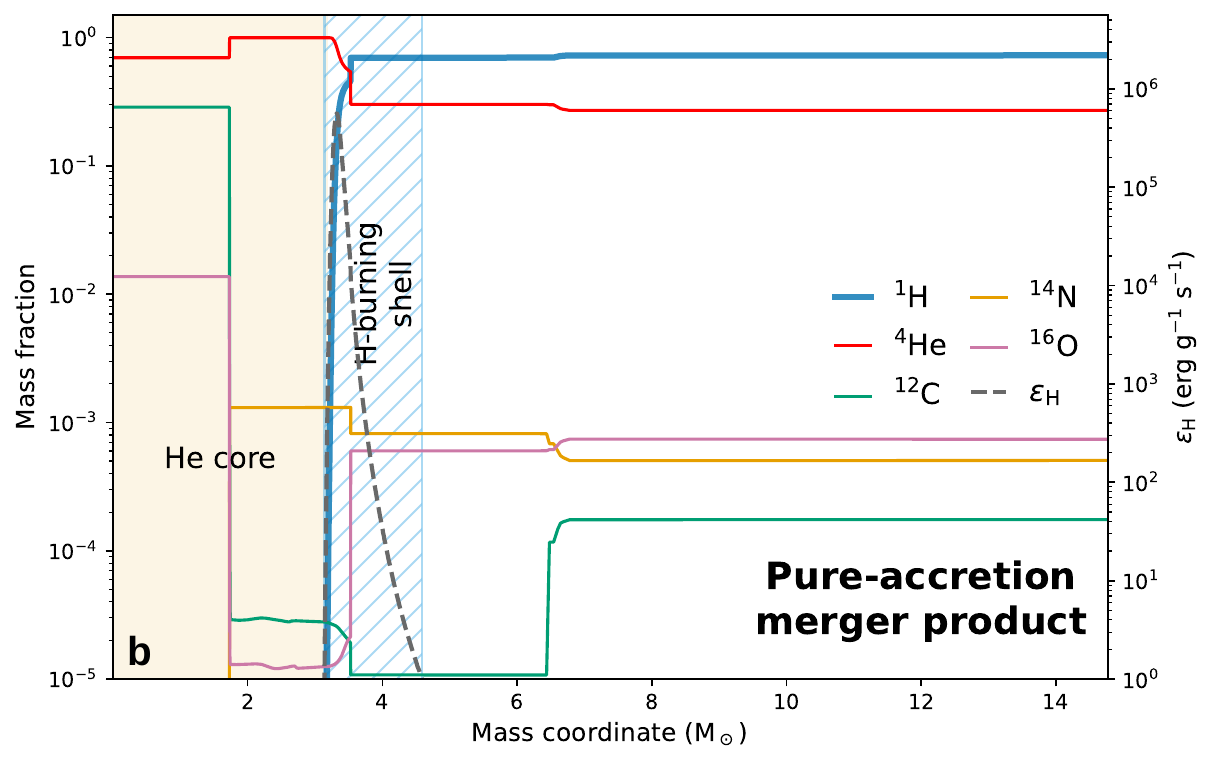}
    \includegraphics[width=0.65\linewidth]{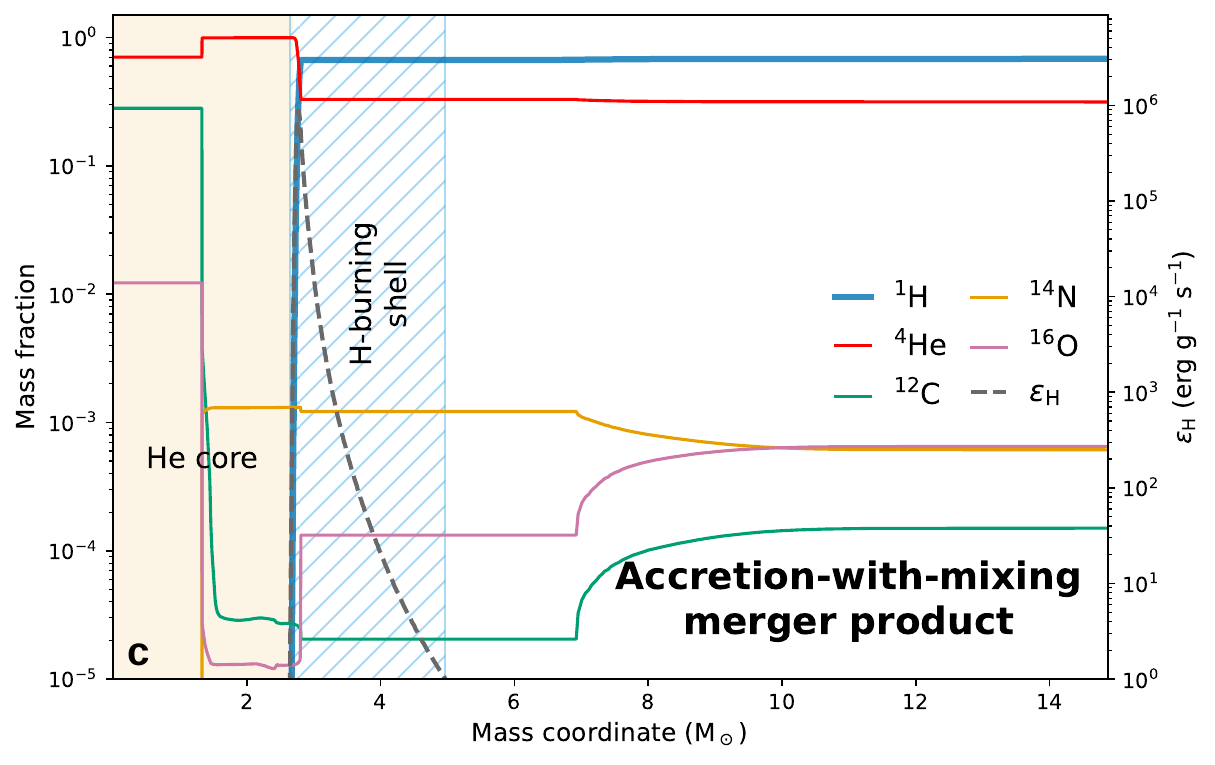}
    \caption{\textbf{Internal abundance profiles of key isotopes, $^{1}$H, $^{4}$He, $^{12}$C, $^{14}$N, $^{16}$O as a function of mass coordinate for a  15\Msun\, star  when the central helium mass fraction has dropped to $X_{\rm He}=0.70$, approximately 20\% into their core He-burning lifetimes for: a. single star, b. pure-accretion merger product,  and c. accretion with mixing merger product formed from a binary with initial mass ratio, $q=0.5$. }The H-burning shell is most extended in the accretion-with-mixing merger product compared to the other models.}
    \label{fig:profiles}
\end{extendeddata}

\begin{extendeddata}
    \centering
    \includegraphics[width=\linewidth]{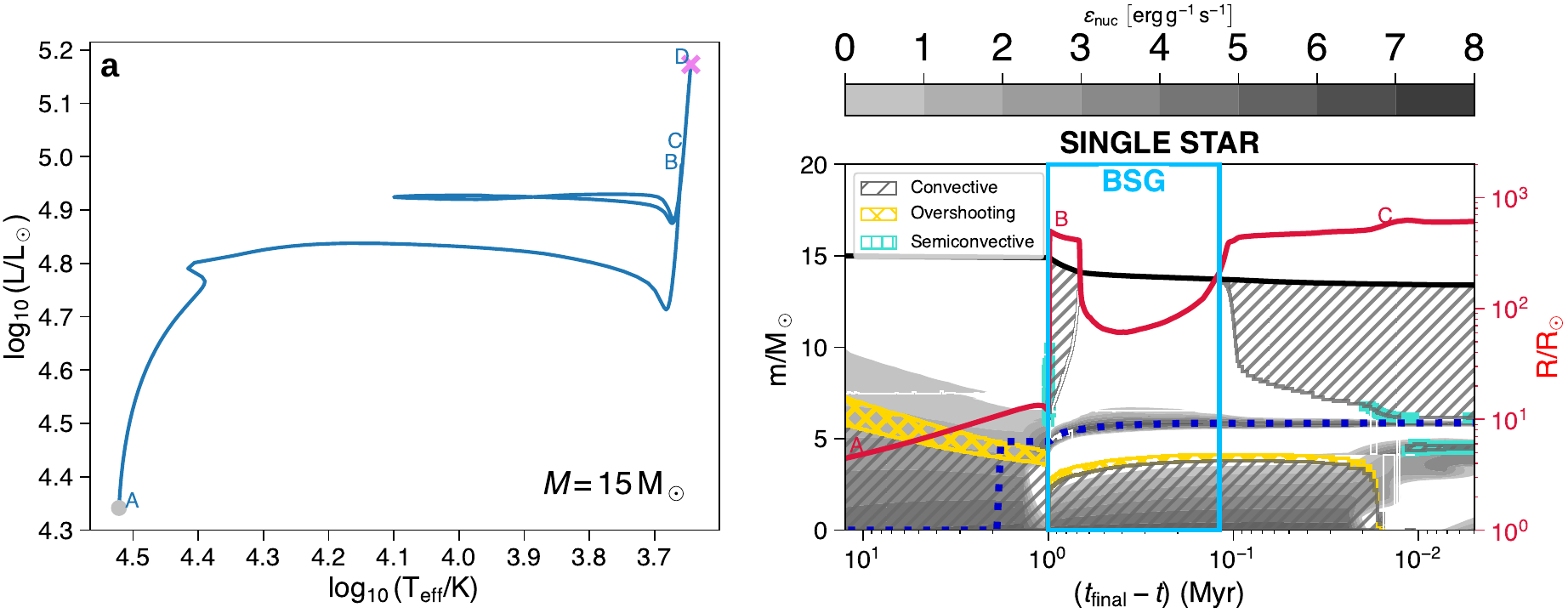}
    \includegraphics[width=\linewidth]{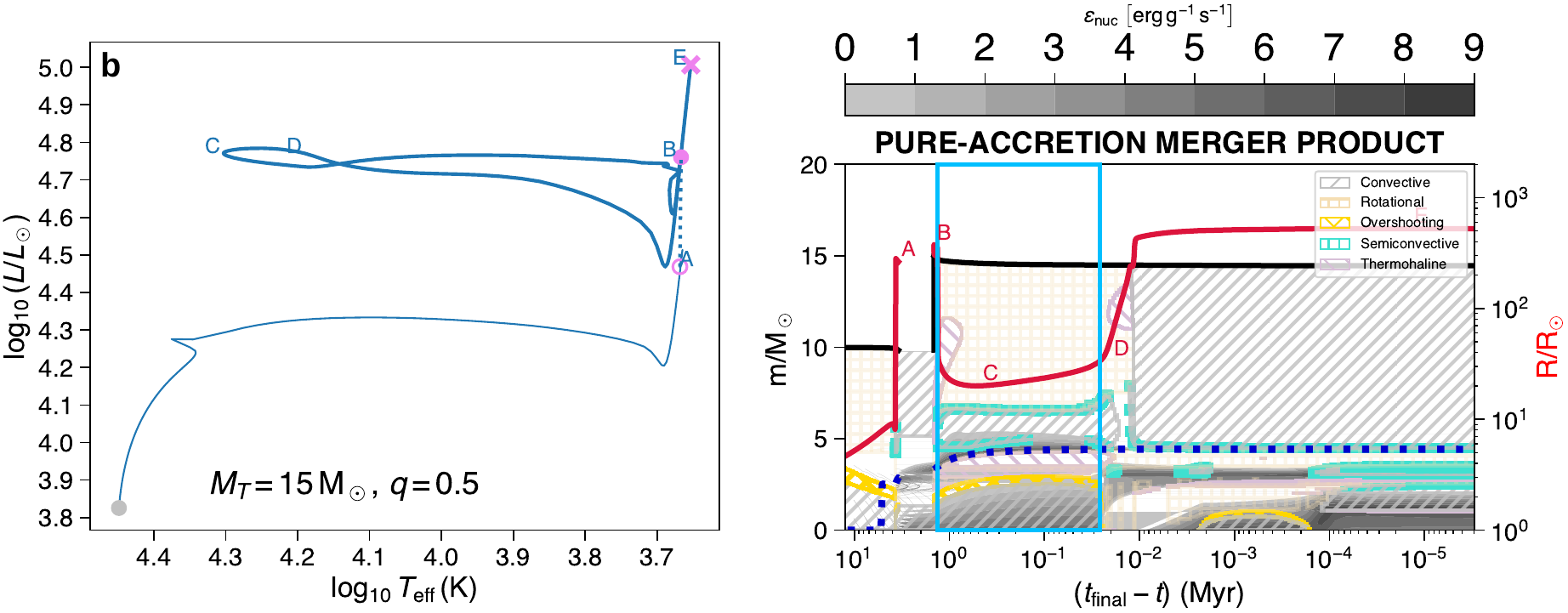}
    \includegraphics[width=\linewidth]{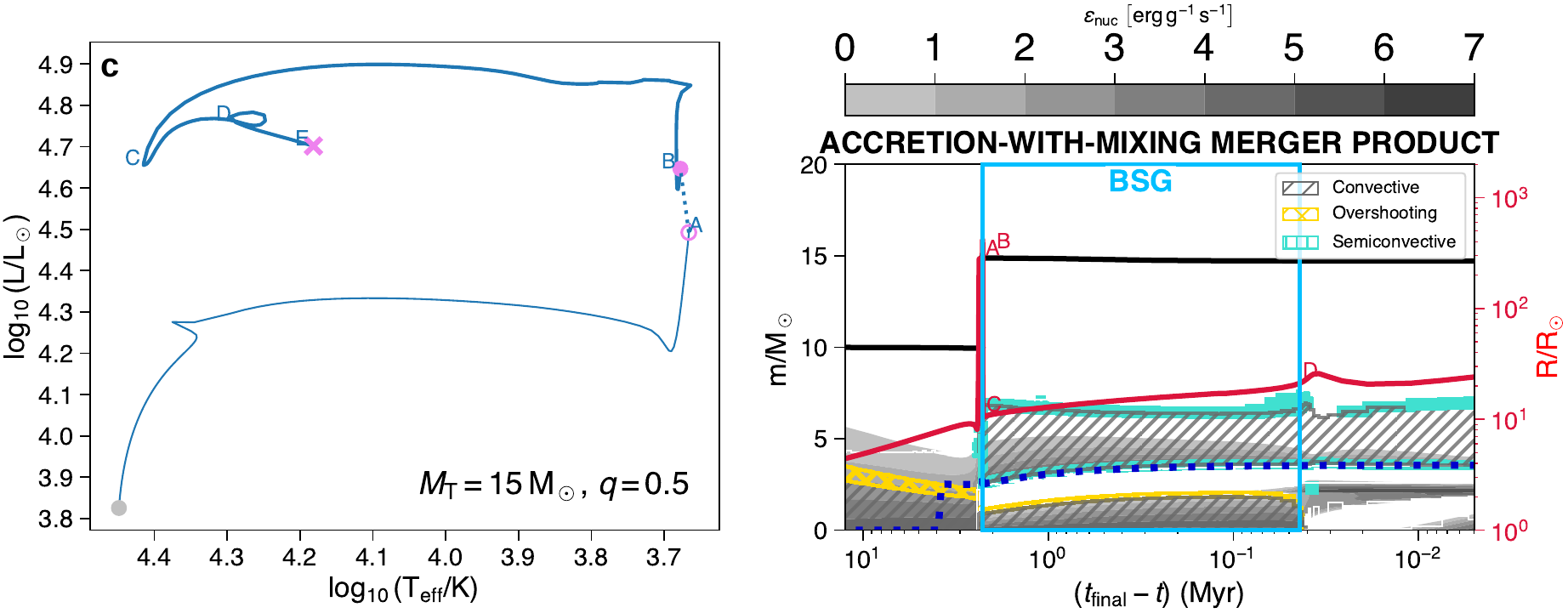}
    \caption{\textbf{HR diagrams and Kippenhahn plots for $15\,\Msun$ stars of SMC metallicity: a. single star and products of b. pure-accretion and c. accretion-with-mixing mergers, both with $q=0.5$.} The specific nuclear energy generation rate ($\epsilon_\mathrm{nuc}$) in erg\,g$^{-1}$\,s$^{-1}$ and the evolution of the mass (black line), radius (red line) and the He-core mass (dotted blue line) are shown 
    as a function of look-back age ($t_{\rm final}-t$) (Myr). In the single-star model: A: Zero Age main sequence, B to C: core He burning and D: core C-depletion. In the post-merger models: A to B: the merger phase, C: hottest point of the post-merger evolution, D: core He-depletion and E: core C-depletion, with the pre-merger evolution of the primary  shown as a thin line in the HR diagram. The light blue box denotes when the star undergoes CHeB as a BSG with log\,$_{10}({T}_\mathrm{eff}/\mathrm{K}) \geq 3.8$.}
    \label{fig:kipp_q0.5}
\end{extendeddata}

\subsubsection{An overview of post-MS merger models in the literature}

\begin{extendeddata}[H]
\centering
\includegraphics[width=0.49\linewidth]{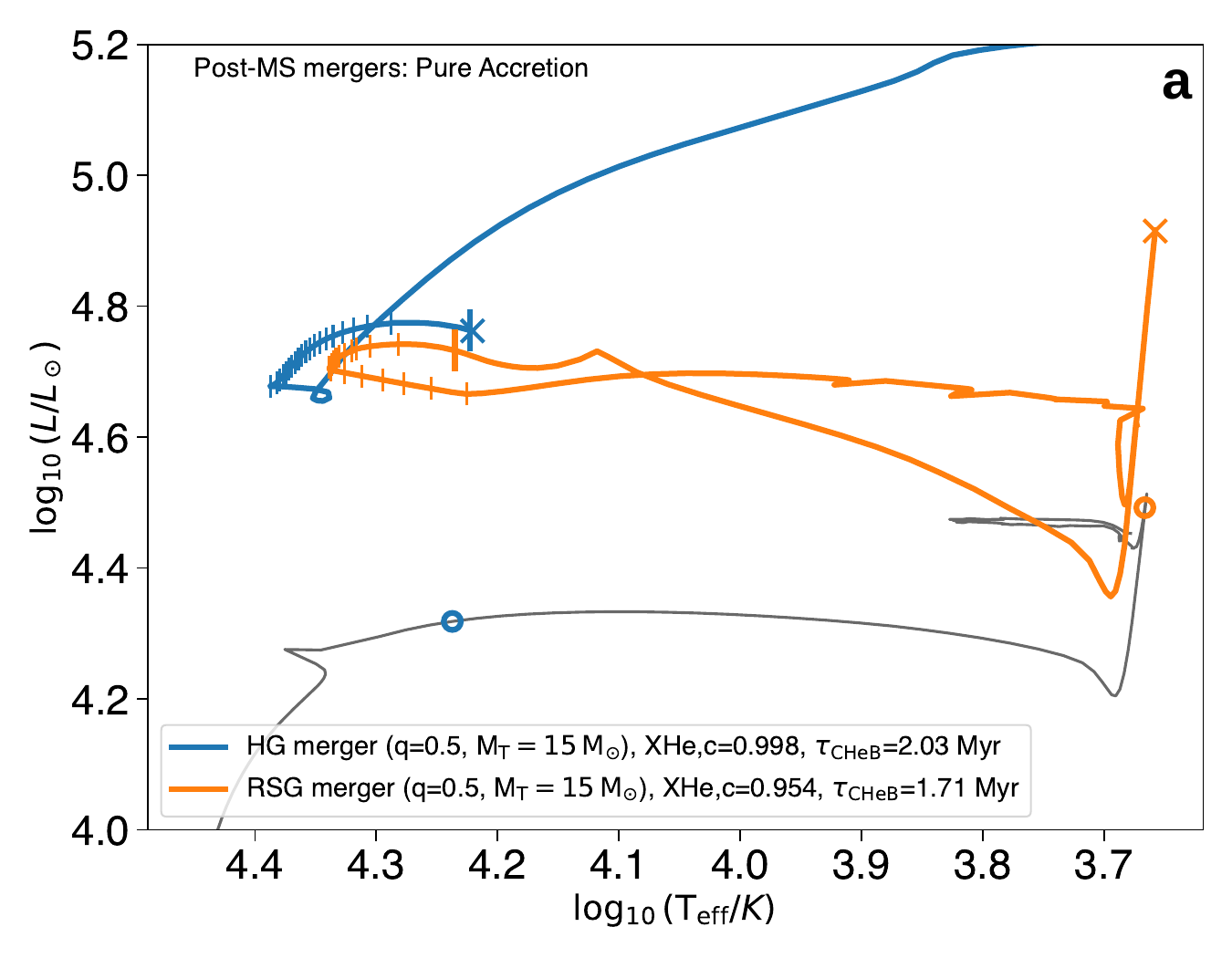}%
\hfill
\includegraphics[width=0.49\linewidth]{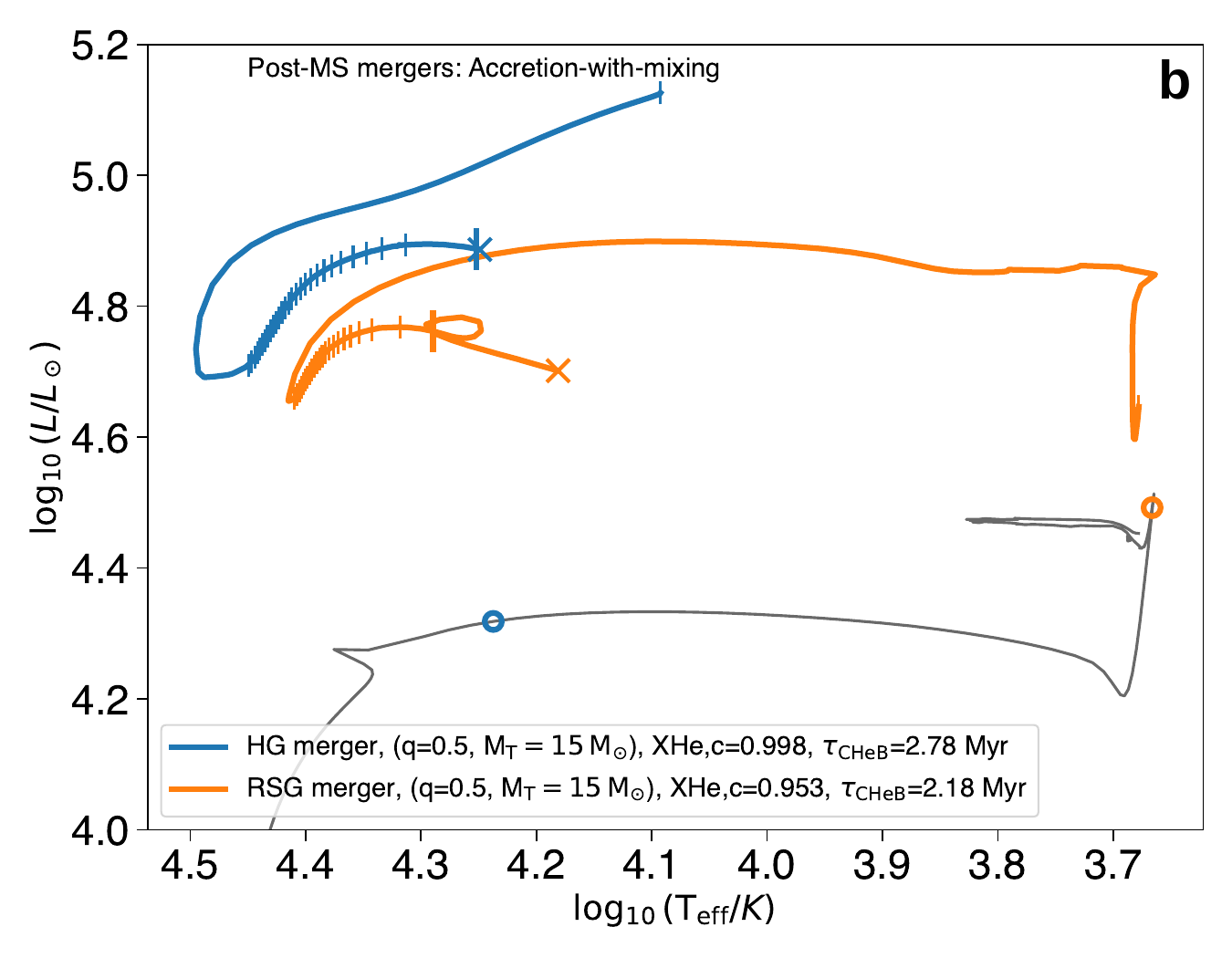}\\[4pt]
\includegraphics[width=0.49\linewidth]{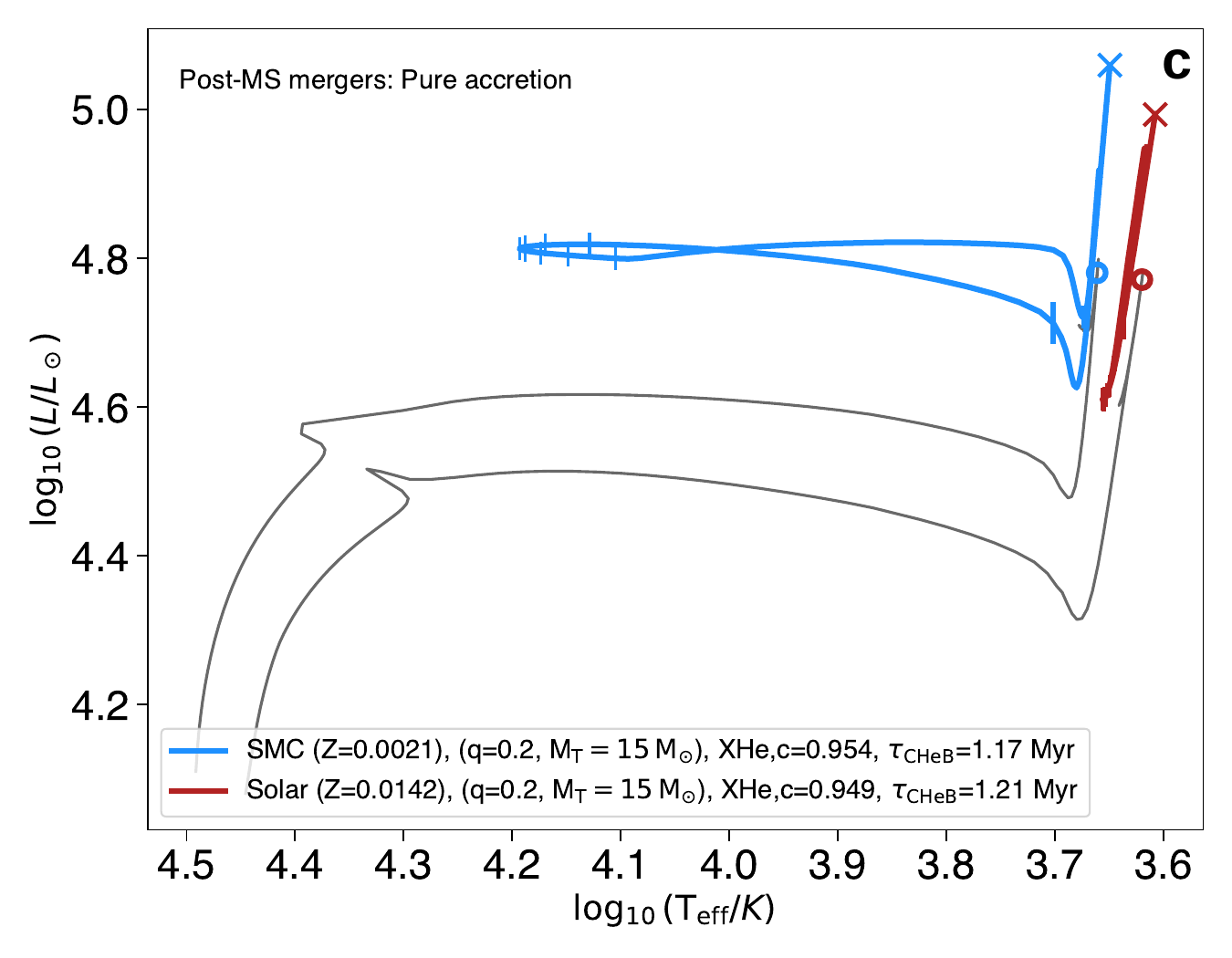}%
\hfill
\includegraphics[width=0.49\linewidth]{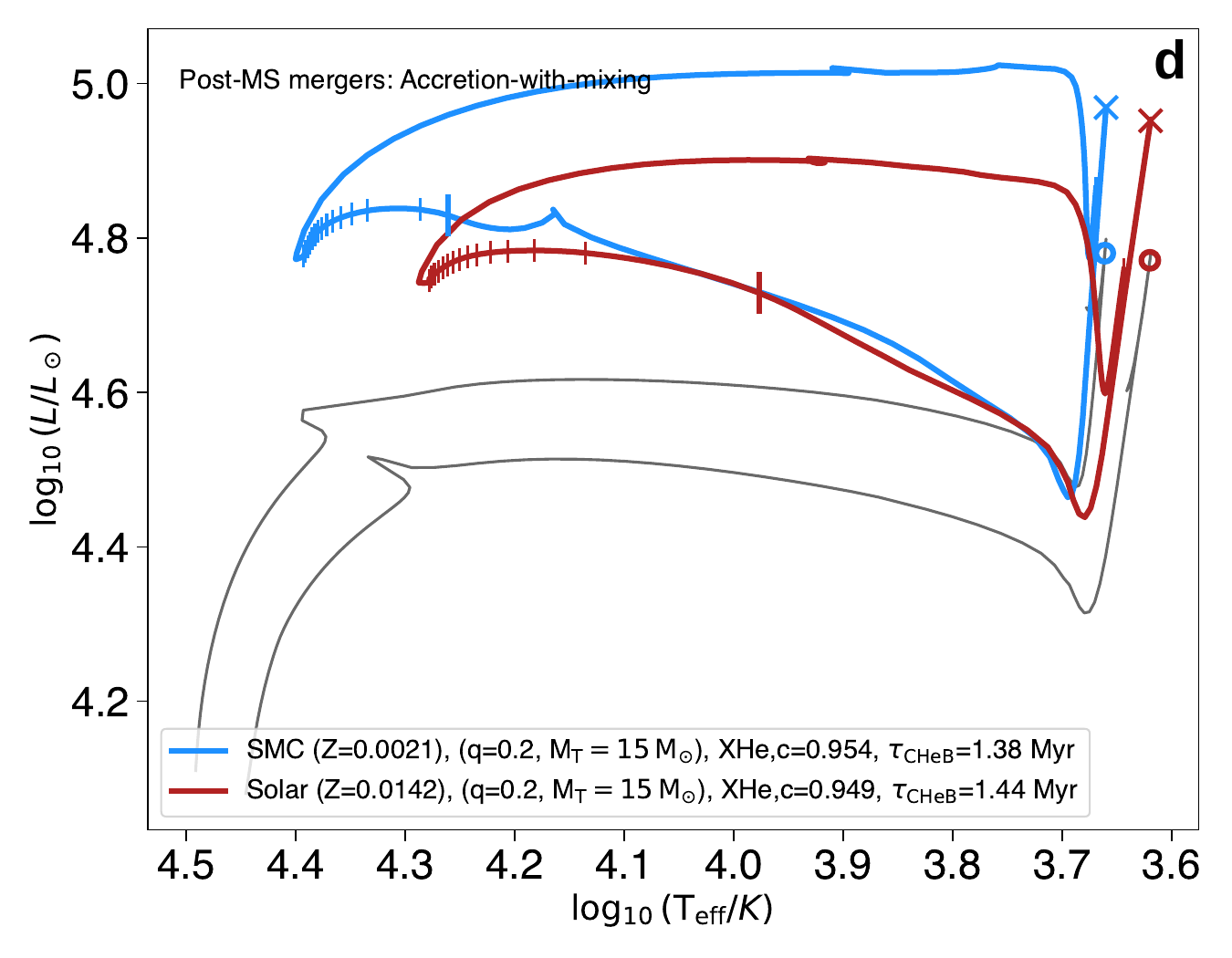}
\caption{\textbf{Evolution of $15\,\Msun$ post-MS merger products in the HR diagram for: \textbf{a}, Pure-accretion mergers of a $q=0.5$ binary with a Hertzsprung-gap (HG) or an RSG primary at SMC metallicity. \textbf{b}, As in a, for accretion-with-mixing mergers. \textbf{c}, Pure-accretion mergers of a $q=0.2$ binary with an RSG primary at SMC and solar metallicities. \textbf{d}, As in c, for accretion-with-mixing mergers.} The grey track shows the primary before the merger, with open circles marking its position at the merger. Post-merger tracks are blue for HG and orange for RSG primaries (a,b), and blue for SMC and red for solar metallicity (c,d). Tick marks are placed every 0.1\,Myr during core He burning, and crosses mark core carbon depletion. Labels give the mass ratio ($q$) and total mass ($M_\mathrm{T}$) of the merging binary, the central He-mass fraction of the primary at merger ($X_\mathrm{He,c}$), and the core He-burning lifetime of the merger product ($\tau_\mathrm{CHeB}$). Rotation is disabled for the HG-primary mergers, consistent with previous models [e.g., \citealp{schneider2024, patton2025, justham2014, pods1992b}].}
\label{fig:HRD_HG_RSG}
\label{fig:hrd_solar_SMC_tracks}
\end{extendeddata}

The merger of two stars in a binary which follows the onset of mass transfer enables complex hydrodynamic flows which cannot be captured in 1D approaches. Eventually, they should be informed by 3D models, which so far are few in the massive star regime and focus mostly on the merger of two core-H burning stars (cf., \citealt{schneider2026} for a recent review). On the other hand,
the merger events are brief, and --- for the post-MS mergers studied here ---  occur at the beginning of or just before core He burning. While the merger process will lead to strong deviations from thermal equilibrium, the merged star will regain its equilibrium after a thermal timescale. Its density structure, and its core He-burning evolution, will be determined by its hydrogen profile at this time.

For the most relevant part of the hydrogen-profile, we follow most previous studies [e.g., \citealp{pods1992b, pods1990, vanbeveren2013, schneider2024, bellinger2024}] in leaving the helium core of the initially more massive star in the binary intact. While this appears natural, since the dredge-out of the helium core material requires a mixing through the steep entropy barrier set up by the vigorous H-burning shell source near core helium ignition, such dredge-up
has been explored in the context of progenitor models for SN\,1987A, where the merger was assumed to happen after core helium exhaustion [e.g., \citealp{pods1990, pods1992b, menon2017}], and found relevant for the pre-supernova core-envelope structure to reproduce the observed light curve and other explosion properties of SN~1987A \citep{menon2019, jerkstrand2020, alp2019, wesson2026, utrobin2021}.

On the other hand, various mixing processes within the H-rich envelope of the merger process appear plausible. During the merger, the companion spirals into the envelope of the primary star and induces viscous drag forces which will induce some mixing, until it dissolves \citep{schneider2019, ivanova2002a,ivanova2002c, ivanova2003}. Due to the simultaneous rapid energy injection, the envelope of the star may puff up and turn largely convective \citep{schneider2019}. The He-enrichment in the core of the injected secondary may induce thermohaline mixing. Therefore, we systematically explore the impact of envelope mixing on merger models by exploring two extreme approaches, i.e., complete envelope mixing in our
``accretion-with-mixing'' models on one hand, and no merger-induced mixing in our
``pure accretion'' models on the other hand. Notably, some mixing may occur in the envelopes of the latter models depending on the adopted accretion rate, which determines how much they puff up during the accretion [cf., \citealt{schurmann2024}].

We initiate the merger process in our primary star models by starting the accretion process after about 5\% of helium has been consumed in their cores, which guarantees thermal equilibrium at this time and facilitates  the numerical convergence during the rapid accretion phase. We have tested this procedure by performing the accretion simulations with rapidly expanding BSG models in the Hertzsprung gap prior to core helium ignition, which yielded little difference after the merger and thermal relaxation (cf., \edfigs~\ref{fig:HRD_HG_RSG} a and b). This result is corroborated by \citet{justham2014}, who found a very weak dependence of
the post-merger evolution on binary orbital period, and by \citet{patton2025} who found that the outcomes of such mergers are largely independent of the adopted 1D modelling approach (except for accretion-with-mixing mergers, which they did not test). On the other hand, \citet{schneider2024} find that a fraction of their merger models initiated by RSG primaries remain RSGs during core He-burning. While this could be due to the higher metallicity (see below) or lower semiconvection efficiency adopted in their models, we note that even based on their results, the majority of merger products are expected to be BSGs, since most mergers are expected to occur with primary stars with radiative envelopes.

As the secondaries in our models have already produced helium in their core by the time of the merger, the envelope of the merger product gets moderately enriched in helium. In our accretion-with-mixing models, which already have He-enriched envelopes because the hydrogen-gradient zone left by the receding convective core during the MS evolution of the primary star is mixed out, the helium enrichment is additionally augmented.

 While some mass loss is expected \citep{schneider2019, schneider2026}, which could be significant in some cases \citep{vetter2024, picco2026} and prevent the merger of the two stars altogether, strong mass loss needs extremely expanded pre-merger primary stars and massive secondaries. An analysis of the binary models of \citet{xu2025_2} shows that in binaries with a 10\Msun\, primary, the envelope binding energies exceed the possibly liberated orbital
energy during the inspiral of the secondary by typically a factor of ten for orbital periods below $\sim 300\,$d, and only approaches the orbital energies above periods $\sim 1000\,$d.
While even a higher orbital than envelope binding energy does not guarantee mass loss or envelope ejection  \citep{ivanova2013}, these numbers imply that mass loss is likely not reducing the envelope masses of the majority of the mergers enough to overpower the effect of the mass gain by the addition of the
secondary to the primary's envelope. This is supported by observations: BSGs with bipolar nebulae, such as MN18 (with a mass of $\approx30\,\Msun$) and Sk\,$-69^{\circ}$202 (with a mass of $\approx22-25\,\Msun$), have  measured nebular masses  of only $\approx1$--$2\,\Msun$ \citep{gvaramadze2015, sugerman2005a}. Sk\,$-69^{\circ}$202 was the progenitor of SN\,1987A and is expected to have formed through a merger. Furthermore, merger-induced mass loss would be most important for the widest merging binaries. For those, the primary's envelope is convective, and a merger can be expected also for mass ratios well above 0.5 [e.g., \citealt{schurmann2025}], which we do not include in our synthetic populations.

As we compute grids of merger models for solar and SMC metallicity with identical assumptions, we can draw conclusions on the metallicity dependence of the behaviour of massive core-helium-burning post-main sequence merger stars.
We find indeed, especially for the lowest considered masses and mass ratios, that our solar metallicity merger products are
significantly redder than our SMC metallicity ones (\edfigs~\ref{fig:hrd_solar_SMC_tracks}c and d), and even produce RSGs for parameters that lead to BSGs in the SMC grid (cf.,  \edfig~\ref{fig:hrd_mergers_solar}). 

\subsection{Construction of the core He-burning massive-star population}
\label{app:pop_synth}

\begin{extendeddata}
  \centering   \includegraphics[width=\textwidth]{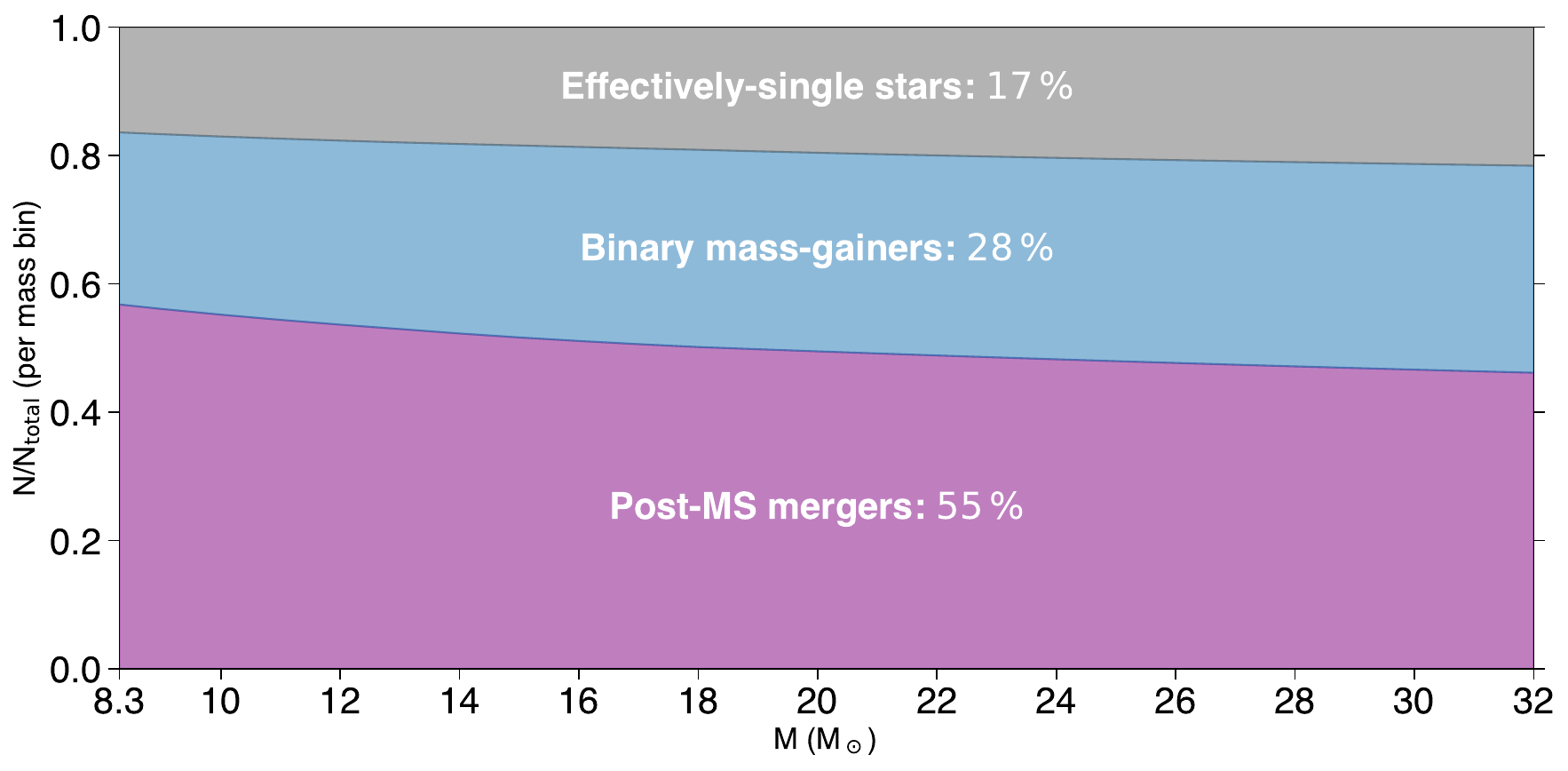}
    \caption{\textbf{Fractions from each evolutionary channel as a function of mass at SMC metallicity for a core He-burning population of massive stars.}}
  \label{fig:Stacked_population}
\end{extendeddata}

\begin{extendeddata}
  \centering
\includegraphics[width=0.84\linewidth]{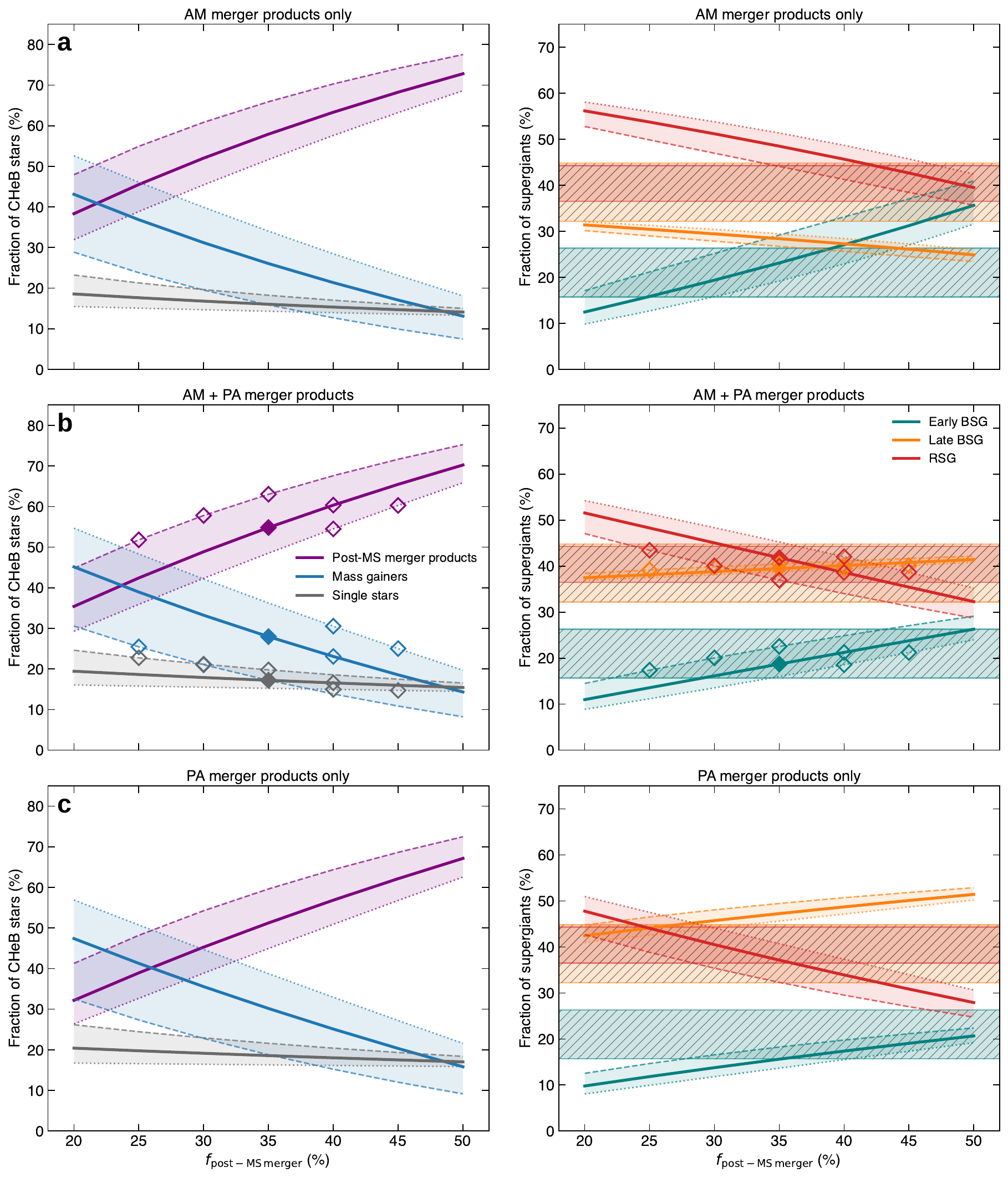}
\caption{\textbf{Fraction of CHeB stars (in \%) at SMC metallicity from each evolutionary channel (left) and the corresponding fraction of supergiants (in \%) in the empirical post-MS region of the HR diagram (right), in a population containing: a. only accretion-with-mixing (AM) merger products, b. an equal mixture of AM and pure-accretion (PA) merger products, and c. only PA merger products.} The fraction of effectively single stars is fixed at $f_{\text{effectively-single}} = 0.30$, while the mass-gainer fraction varies as $1 - f_{\text{post-MS merger}} - 0.30$. Dashed lines represent the population containing only non-conservatively formed mass-gainers and dotted lines only conservatively formed mass-gainers. Solid lines show a population in which half of the mass-transferring binaries undergo each mode of mass transfer. Horizontal hatched bands in the right panels show the observed supergiant fractions and their $1\sigma$ uncertainties (Fig.~\ref{fig:SMC_data}). Diamonds indicate the combinations of sub-populations for which all three supergiant fractions lie within these bands simultaneously. Filled diamonds represent the fiducial population that reproduces the observed mean supergiant fractions, as in Fig.~\ref{fig:HRD_combined}.}
  \label{fig:panel_population}
\end{extendeddata}

\begin{table*}[!htbp]
\extdatatable
\centering
\caption{By supergiant type: fractional contribution of early BSGs, late BSGs, and RSGs to the fiducial CHeB population cooler than the empirical TAMS line in the HR diagram and the fractional contribution of each evolutionary channel to each supergiant type (PA: pure-accretion mergers and AM: accretion-with-mixing mergers). CHeB population: fractional contribution of each channel to the overall CHeB population, divided into stars cooler than the empirical TAMS line and stars that overlap with the MS.}
\label{tab:TL_split_BLOeM}
\resizebox{\textwidth}{!}{%
\begin{tabular}{lr|cccc}
\hline\hline
\multicolumn{6}{c}{\textbf{SMC}} \\
\hline
 & Fraction of & \multicolumn{4}{c}{Channel contribution (\%)} \\
 & population (\%) & PA merger & AM merger & Effectively-single & Mass-gainer \\
\hline
\multicolumn{6}{l}{\textit{By supergiant type}$^a$} \\
Early BSG & 19 & 48 & 50 & 1 & 1 \\
\hline
Late BSG & 39 & 44 & 3 & 20 & 33 \\
\hline
RSG & 42 & 5 & 1 & 36 & 58 \\
\hline\hline
\multicolumn{6}{l}{\textit{CHeB population}$^b$} \\
Cooler than TAMS & 76.3 & 23.1 & 8.0 & 17.2 & 28.0 \\
\hline
MS overlap & 23.7 & 0.7 & 23.1 & 0.0 & 0.0 \\
\hline
Overall & 100.0 & 23.7 & 31.1 & 17.2 & 28.0 \\
\hline\hline
\end{tabular}%
}
\par\smallskip
{\footnotesize $^{a}$ Fractions are relative to the supergiants cooler than the empirical TAMS line; the channel contributions in each row sum to $100\%$. $^{b}$ All values are percentages of the overall CHeB population: the channel contributions in each row sum to the value in the first column, and the first two rows sum to the third. Small differences in the sums are due to rounding.}
\end{table*}


\subsubsection{Birth probabilities and statistical weights}

We assume a constant star formation rate in our synthetic population.  
To estimate the relative fraction of core He-burning stars in this population from each evolutionary channel, we assign each model $i$ a statistical weight, $w_{i}^{\rm ch}$, that depends on its evolutionary channel:
\begin{equation}
    w_{i}^{\rm ch} \propto \text{birth probability} \times \text{CHeB lifetime} \times f_\mathrm{ch},
\label{eq:weight_general}
\end{equation}
where $f_{\rm ch}$ is the fraction of massive stars that evolve through each channel, such that $f_{\rm effectively\text{-}single} + f_{\rm post\text{-}MS\,merger} + f_{\rm gainer} = 1$. We fix  $f_{\rm effectively\text{-}single}=0.30$ according to observations of massive stars \citep{sana2012, sana2025}; therefore only $f_{\rm post\text{-}MS\,merger}$ and $f_{\rm gainer}$ are varied in our population model (Fig.~\ref{fig:CHeB_lifetimes}c). For the binary channels, an additional factor $q_{\rm wt}$ enters the statistical weight which we explain further below.  For our merger products, we assume a weak dependence on initial period since their core He-burning evolution is similar whether the primary merges in the Hertzsprung gap or as an RSG (\edfig~\ref{fig:HRD_HG_RSG}).

We calculate the relative birth probability of each star using the Salpeter initial mass function (IMF) \citep{salpeter1955}: for effectively single stars this is evaluated directly with their initial masses ($M_\mathrm{i}$), whereas for merger products and mass gainers it is evaluated at the initial primary mass of the progenitor binary ($M_{1,i}$). 

Our model grid is sampled in initial mass $M_\mathrm{i}$ for the single-star models and in total binary mass $M_\mathrm{T}$ for the merger products. Both have values of $8.3, 9, 10, 11, \ldots, 32\,\Msun$, with intervals of approximately $1\,\Msun$. Although the mass-gainers are represented by single-star models of their equivalent mass, they have different birth probabilities, since these depend on the primary masses of their progenitor binaries.
 
To calculate the relative birth probability, we require the mass interval between the models. For effectively single stars, this is the grid interval itself, $\mathrm{d}M = 1\,\Msun$. For merger products and mass-gainers, it is the corresponding interval in the primary masses of their progenitor binaries, $\mathrm{d}M_1$. 
For example, merger products with $M_\mathrm{T}=10$ and $11\,\Msun$ and $q=0.5$ have primaries of $M_1=6.67$ and $7.33\,\Msun$. If each model represented an interval of $1\,\Msun$ in $M_1$, these intervals would overlap and primaries of $6.83$--$7.17\,\Msun$ would be counted twice. Therefore, in this example, the primary mass of the merger products covers an interval of only $\mathrm{d}M_1=0.67\,\Msun$.
For merger products and mass-gainers, we therefore evaluate the IMF at $M_{1,i}$, the centre of this interval, and multiply it by the interval width, $\mathrm{d}M_{1,i}$, following \citet{menon2021}. The relative birth probability is calculated as:

\begin{equation}
\xi_{i} \propto
\begin{cases}
M_{i}^{-2.35}\,\mathrm{d}M_{i} & \text{for effectively single stars,}\\
M_{1,i}^{-2.35}\,\mathrm{d}M_{1,i} & \text{for merger products and mass-gainers,}
\end{cases}
\label{eq:birth_prob}
\end{equation}
where $i$ is the index of the model, d$M_i=1$ for effectively single stars and d$M_{1,i}$ is the mass interval for primary masses as explained above,  $M_{i}$ is the initial mass of a single star and $M_{1,i}$ is the initial primary mass of the progenitor binary for the mass gainer and merger product. 

For merger products, the initial primary mass and the corresponding factor are:
\begin{equation}
M_{1,i} = \frac{M_{\mathrm{T},i}}{1+q}, \qquad \frac{\mathrm{d}M_1}{\mathrm{d}M_\mathrm{T}} = \frac{1}{1+q},
\label{eq:M1_merger}
\end{equation}
where $M_{\mathrm{T},i}$ and $q$ are the total mass and initial mass ratio of the progenitor binary. For mass-gainers, the primary mass depends on whether the gainer was formed through conservative or non-conservative mass transfer. We work backwards from the final gainer mass after mass transfer ($M_\mathrm{gainer}$), which is represented in our population by a single-star model of equivalent initial mass $M_\mathrm{i}$. In the completely non-conservative case, where mass-transfer efficiency is zero, none of the transferred mass is accreted, so $M_\mathrm{gainer}$ remains the initial secondary mass of the mass-transferring binary and therefore, the initial primary mass of this gainer and the corresponding factor are given as

\begin{equation}
M_1 = \frac{M_\mathrm{gainer}}{q}, \qquad \frac{\mathrm{d}M_1}{\mathrm{d}M_\mathrm{gainer}} = \frac{1}{q}.
\end{equation}

In the completely conservative case, the gainer accretes the entire envelope of the primary, so that $M_\mathrm{gainer} = (1+q)M_1 - M_\mathrm{core}(M_1)$ and hence

\begin{equation}
M_1 = \frac{M_\mathrm{gainer} + M_\mathrm{core}(M_1)}{1+q}, \qquad \frac{\mathrm{d}M_1}{\mathrm{d}M_\mathrm{gainer}} = \frac{1}{1+q-\mathrm{d}M_\mathrm{core}/\mathrm{d}M_1},
\end{equation}

where $M_\mathrm{core}(M_1)$ is the He-core mass at the TAMS from the Hurley core-envelope mass relation \citep{hurley2000}. Since $M_\mathrm{core}$ itself depends on $M_1$, this relation is solved iteratively. As an example, consider a $10\,\Msun$ mass-gainer formed in a binary with $q=0.6$. If it was formed through non-conservative mass transfer, it retains none of the transferred mass and the initial primary mass of its progenitor binary is $M_1 = M_\mathrm{gainer}/q = 16.7\,\Msun$, whereas if it was formed through conservative mass transfer, the entire envelope of the donor is accreted and $M_1 \approx 6.9\,\Msun$.

The statistical weights of the models in each channel are then:
\begin{subequations}
\label{eq:weights}
\begin{align}
w_{i}^{\rm single} &\propto f_{\rm effectively\text{-}single} \cdot \xi_{i,\rm single} \cdot \tau_{i,\rm single}, \label{eq:w_single}\\
w_{i}^{\rm merger} &\propto \tfrac{1}{2}\, f_{\rm post\text{-}MS\,merger} \cdot q_{\rm wt} \cdot \xi_{i,\rm merger} \cdot \tau_{i,\rm merger}, \label{eq:w_merger}\\
w_{i}^{\rm gainer} &\propto f_{\rm gainer} \cdot q_{\rm wt,g} \cdot \xi_{i,\rm gainer} \cdot \tau_{i,\rm single}, \label{eq:w_gainer}
\end{align}
\end{subequations}
where $\xi_i$ is the relative birth probability and $\tau_i$ the core He-burning lifetime of model $i$. The factors $q_{\rm wt}$ and $q_{\rm wt,g}$ give equal weight to each mass ratio within a channel, consistent with the near-flat mass-ratio distribution observed for massive binaries \citep{sana2012}.

The factor of $1/2$ in $w^{\rm merger}_i$ reflects the fiducial population assumption that the pure-accretion and accretion-with-mixing channels occur equally (the consequences of changing this are shown in \edfig~\ref{fig:panel_population}). As each mass ratio is equally sampled from $q \in \{0.2, 0.3, 0.4, 0.5\}$ in our pure-accretion grid, $q_{\rm wt}$ is assigned 1/4, i.e., each $q$-grid (25 models each) contributes equally to the pure-accretion mergers. Similarly, as we compute models for $q \in \{0.2, 0.5\}$ (25 models each) in our accretion-with-mixing grid, $q_{\rm wt}$ is set as 1/2; we assume that mergers of $q=0.3$ binaries are represented by the $q=0.2$ models and those of $q=0.4$ binaries by the $q=0.5$ models. We verify that by interpolating the core He-burning lifetimes for $q=0.3$ and $0.4$ between these two grids, our population predictions (in Fig.~\ref{fig:HRD_combined}) do not change significantly (by less than 0.5 percentage points).

We assume stable mass-transferring binaries that produce the gainers to occur from binaries with higher initial mass ratios than the mergers, i.e., $q \in \{0.6, 0.7, 0.8, 0.9, 1.0\}$; $q_{\rm wt,g}$ is hence assigned as 1/5. For their core He-burning lifetimes, we use the lifetime of the single-star model corresponding to the gainer mass.  $\xi_{i,\rm gainer}$ is the birth probability of the mass-gainer, which depends on whether it was formed through completely conservative or completely non-conservative mass transfer. If gainers occur equally from both types, as in our fiducial population, we take the mean of the birth probabilities from these two mass-transfer limits.

The fractional contribution ($F_{\rm ch}$) from each evolutionary channel to the core He-burning population (Figs.~\ref{fig:CHeB_lifetimes}c and \ref{fig:HRD_combined})  is then calculated as:
\begin{equation}
    F_{\rm ch} = \sum_{i} w_{i}^{\rm ch}
\end{equation}

The overall core He-burning population is normalised such that $\sum_{\rm ch} F_{\rm ch} = 1$. This combined synthetic population gives the fraction of core He-burning stars from each evolutionary channel, as well as the fractions of different supergiants which can be compared directly with those observed in the SMC. To calculate the relative fraction of stars in the HR diagram in Fig.~\ref{fig:HRD_combined}, we distribute the statistical weight of each model across bins of $0.025$\,dex in both $\log_{10}(L/L_\odot)$ and $\log_{10}(T_\mathrm{eff}/\mathrm{K})$.

\subsubsection{Robustness of post-MS merger populations}

\begin{extendeddata}[H]
  \centering
    \includegraphics[width=0.7\linewidth]{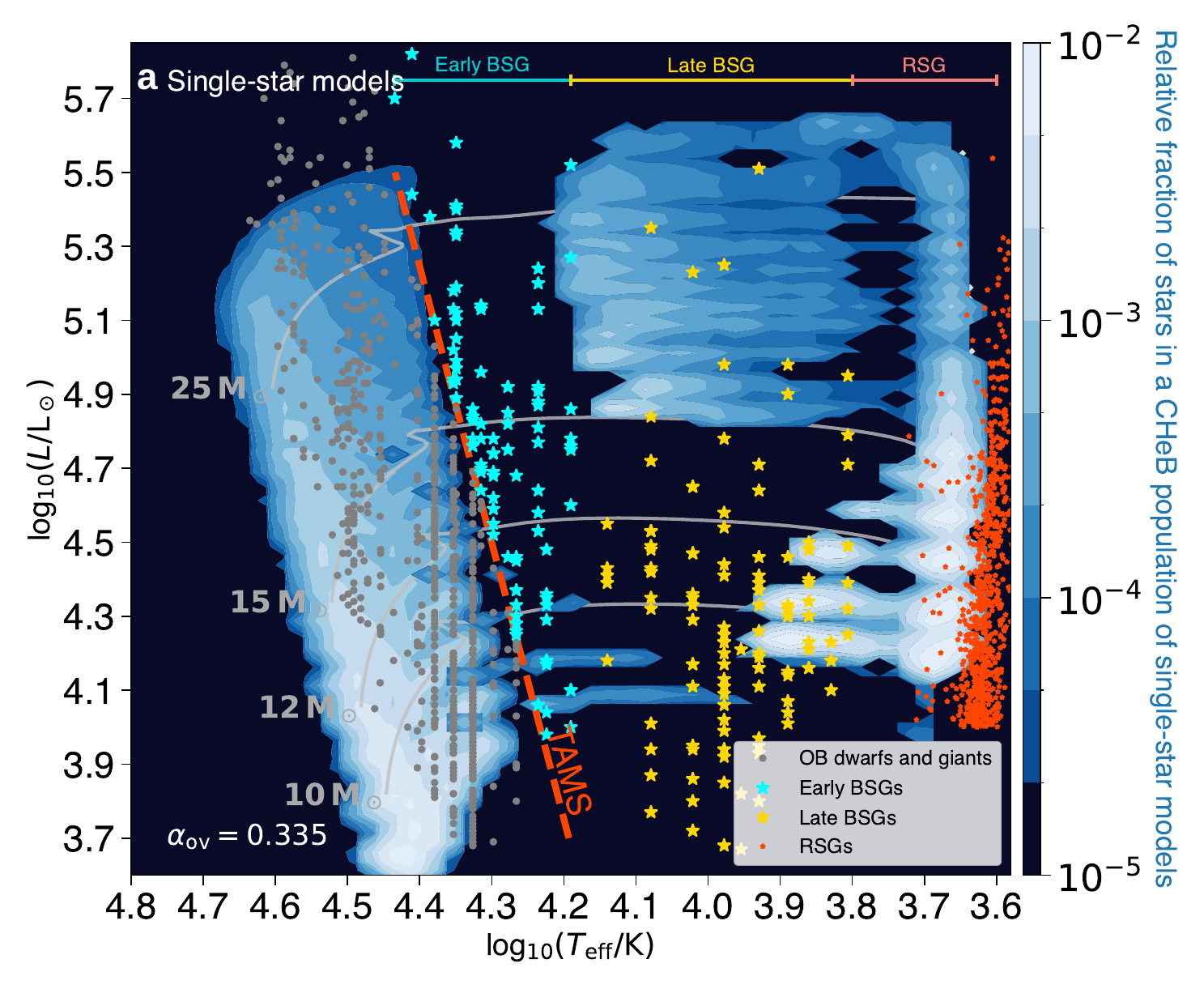}
  \includegraphics[width=0.7\linewidth]{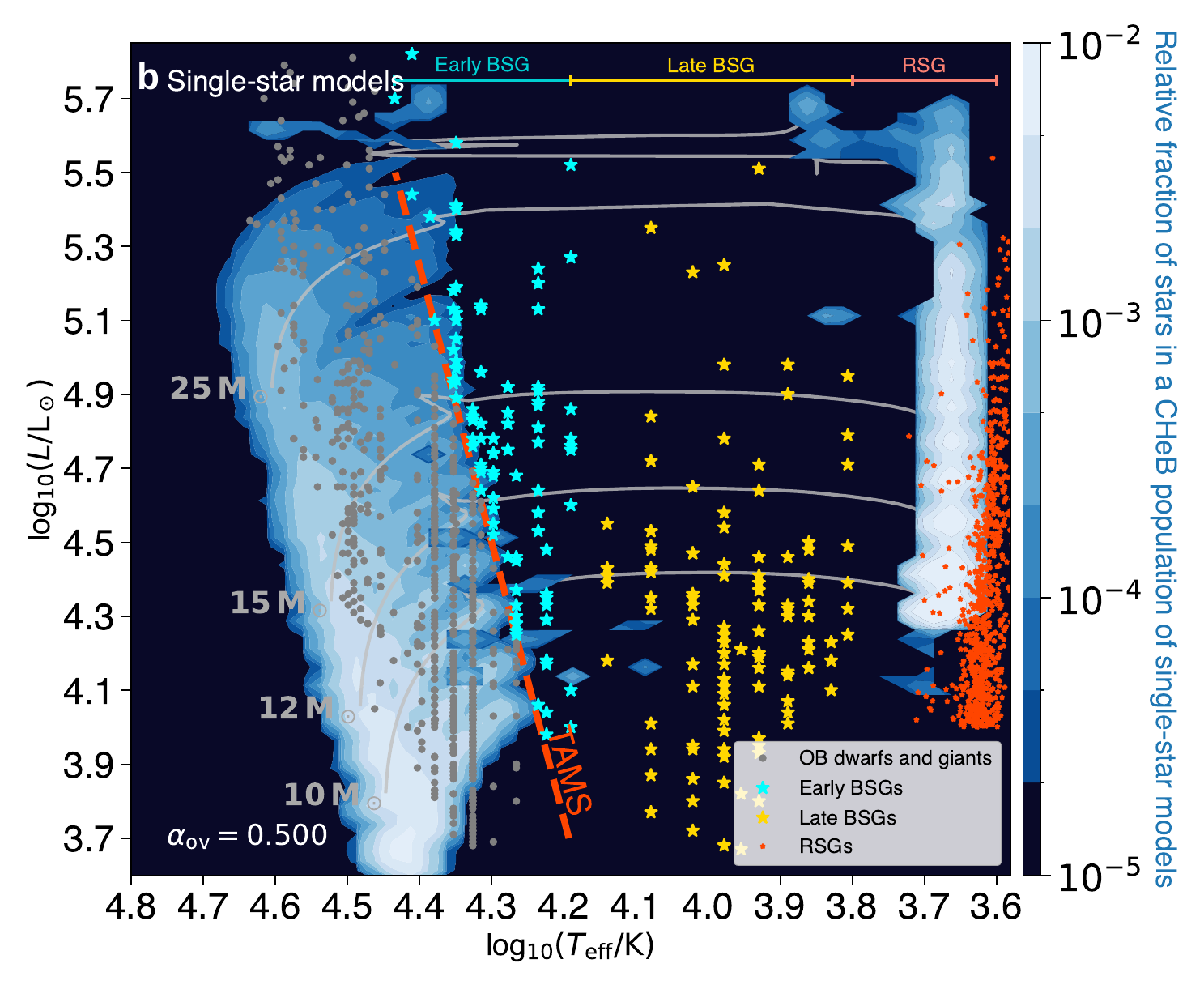}
    \caption{\textbf{Relative fractions of a synthetic population built from single-star models with  a core overshooting efficiency of $\alpha_\mathrm{ov}=0.335$ (a) and $\alpha_\mathrm{ov}=0.500$ (b) at SMC metallicity, in the HR diagram.} The `blue supergiant problem' viz., the low density region of stars predicted by single-star models is clearly demonstrated, particularly in the early BSG region. Over-plotted data are the same as in Fig.~\ref{fig:HRD_combined}.}
  \label{fig:hrd_singles_SMC}
\end{extendeddata}

\begin{extendeddata}[H]
     \begin{subfigure}{\linewidth}
         \centering
  \includegraphics[width=\linewidth]{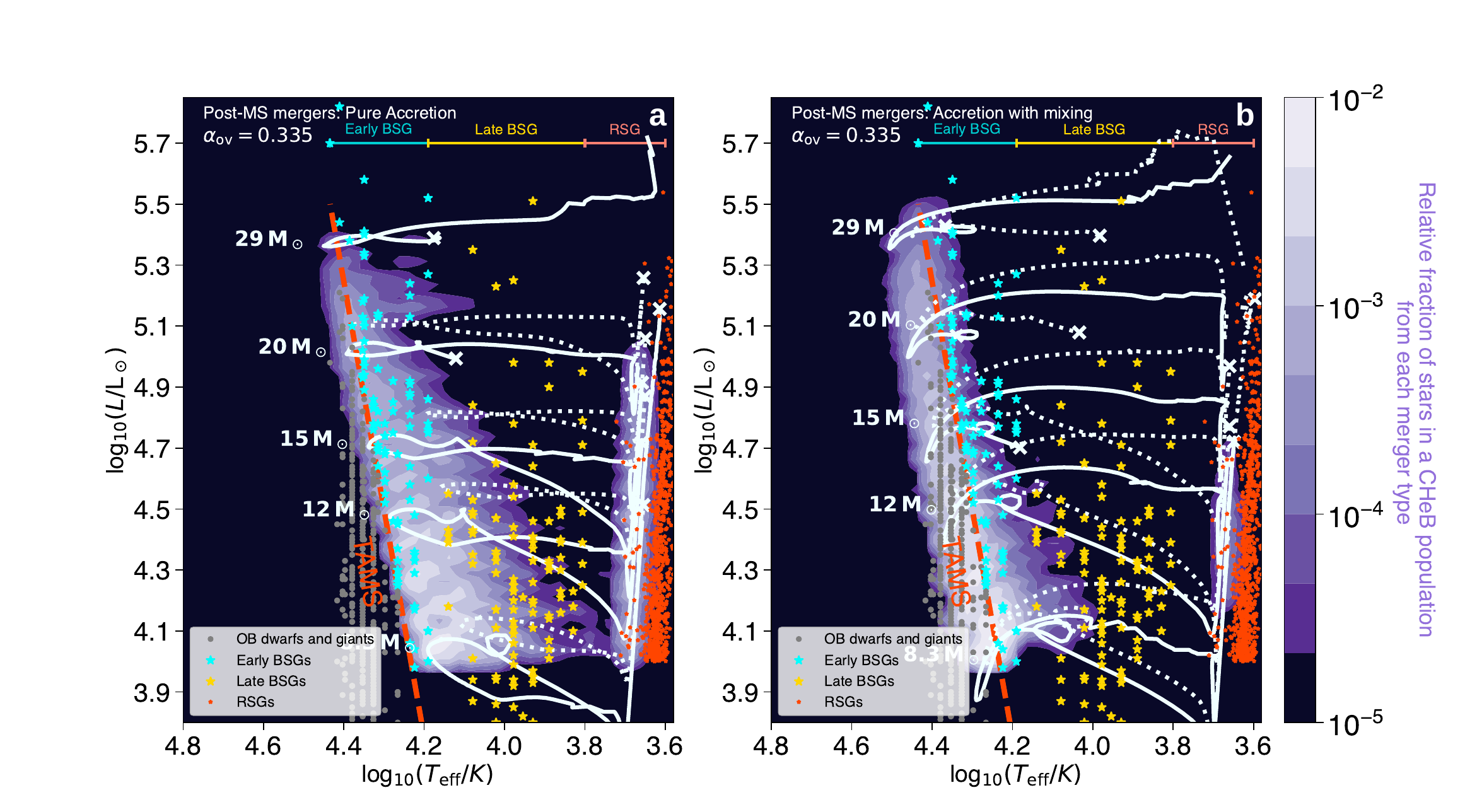}
     \end{subfigure}
     \hfill
     \begin{subfigure}[b]{\linewidth}
         \centering
  \includegraphics[width=\linewidth]{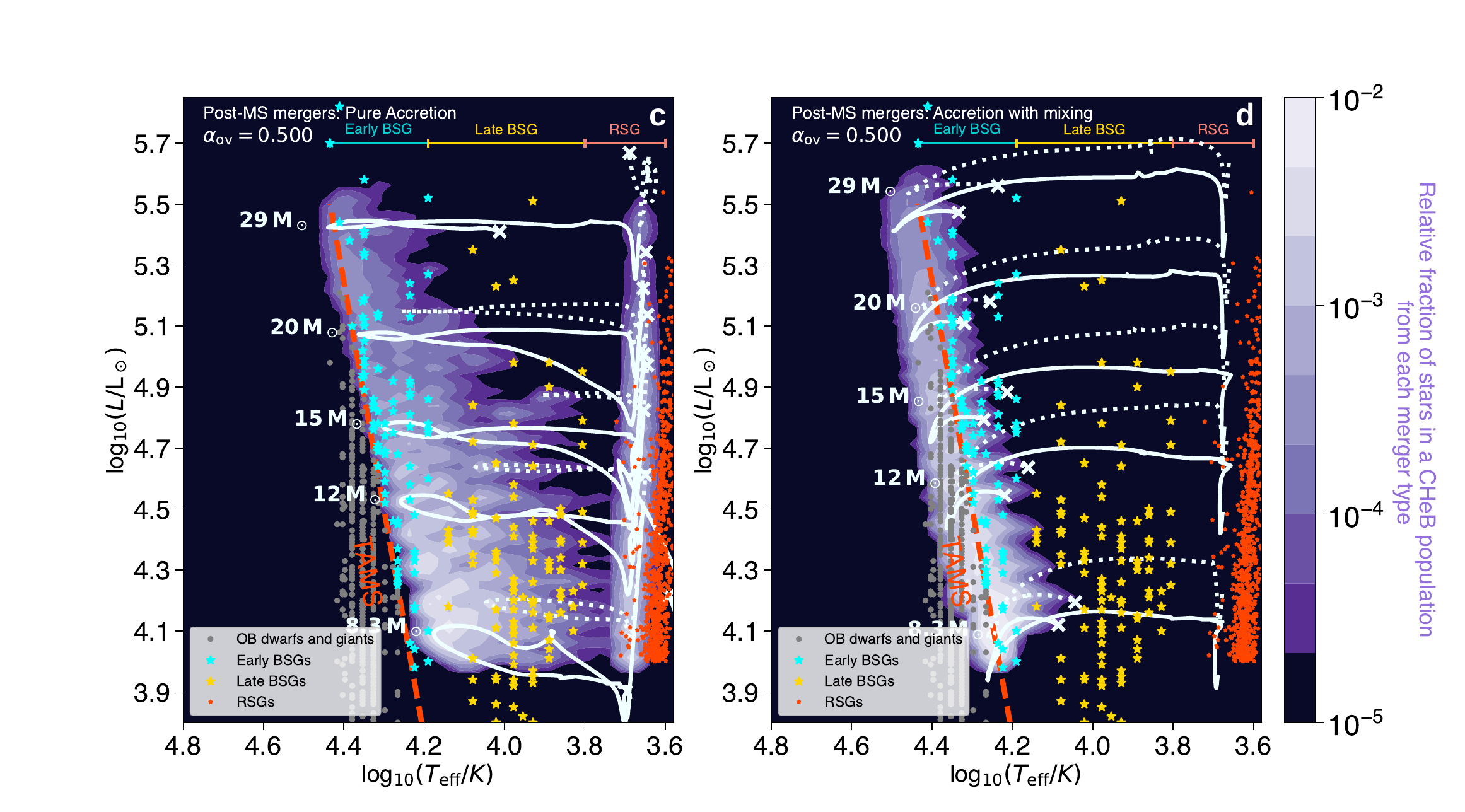}
     \end{subfigure}
   \caption{\textbf{Relative fractions of a synthetic population consisting solely of pure-accretion merger products and accretion-with-mixing merger products  for two different core-overshooting efficiency values: a, b. $\alpha_\mathrm{ov}=0.335$ and c, d. $\alpha_\mathrm{ov}=0.500$  at SMC metallicity.} Selected evolutionary tracks are plotted for $q=0.2$ (dotted lines) and $q=0.5$ (solid lines).  Over-plotted data are the same as in Fig.~\ref{fig:HRD_combined}.}
  \label{fig:hrd_mergers_SMC}
\end{extendeddata}

\begin{extendeddata}[H]
     \begin{subfigure}{\linewidth}
         \centering
  \includegraphics[width=\linewidth]{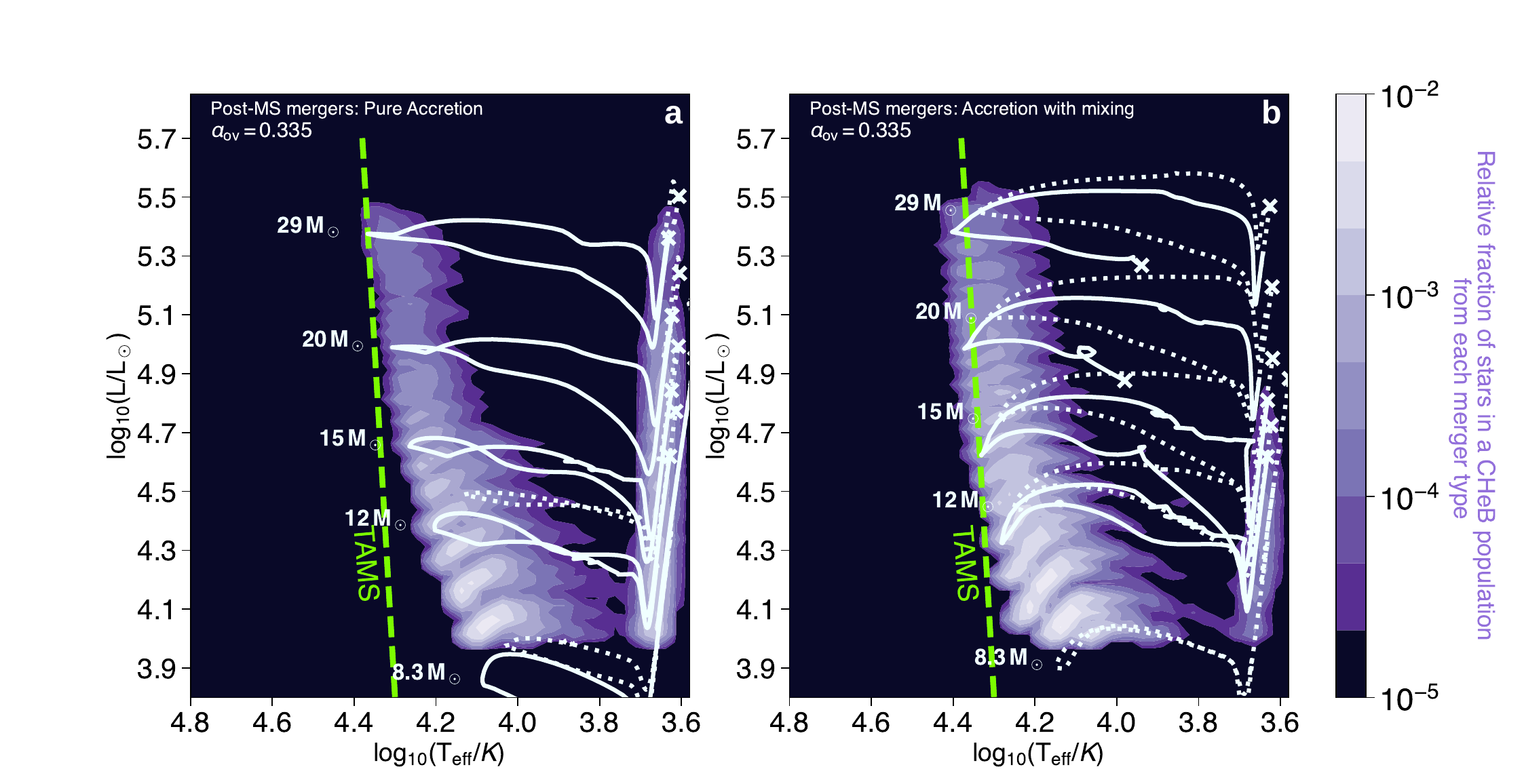}
     \end{subfigure}
     \hfill
     \begin{subfigure}[b]{\linewidth}
         \centering
  \includegraphics[width=\linewidth]{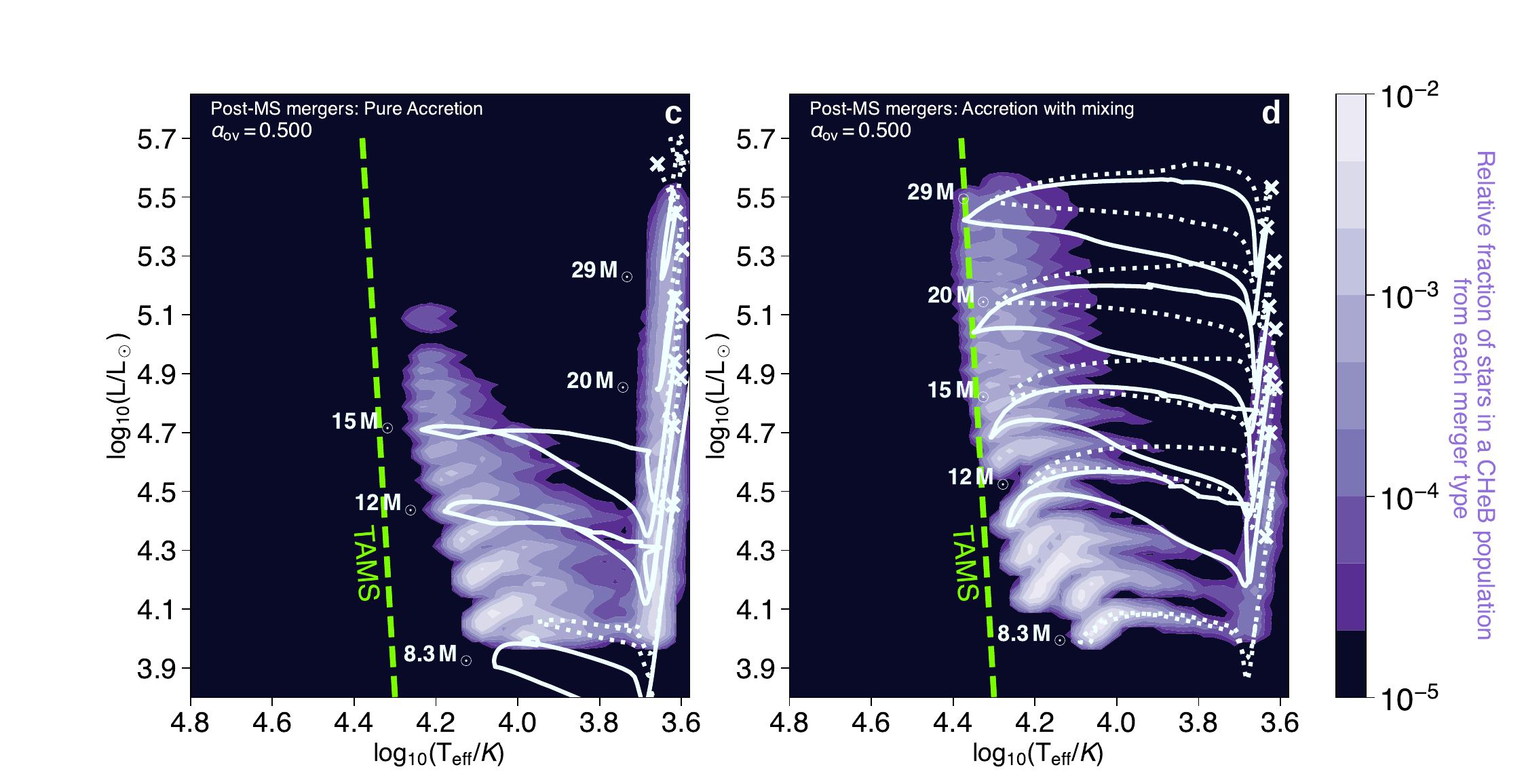}
     \end{subfigure}
   \caption{\textbf{Relative fractions of a synthetic population consisting solely of pure-accretion merger products and accretion-with-mixing merger products for two different core-overshooting efficiency values: a, b. $\alpha_\mathrm{ov}=0.335$ and c, d. $\alpha_\mathrm{ov}=0.500$  at solar metallicity.} Selected evolutionary tracks are plotted for $q=0.2$ (dotted lines) and $q=0.5$ (solid lines).  The empirical TAMS line plotted here (green dashed line) is taken from \citet{deburgos2025}, determined for Galactic massive stars. No observed population is over-plotted, since the Milky Way has no homogeneously classified post-MS supergiant census similar to the BLOeM survey census.}
  \label{fig:hrd_mergers_solar}
\end{extendeddata}

The efficiency of core overshooting determines the split between MS and post-MS stars. \edfig~\ref{fig:hrd_singles_SMC} shows how this efficiency impacts a population built from single-star models. Choosing $\alpha_\mathrm{ov}=0.500$ aligns the synthetic MS population closely with the empirical TAMS, but suppresses blue loops such that the models spend their entire core He-burning phase as RSGs. A value of $\alpha_\mathrm{ov}=0.335$ is instead conducive to blue loops and thereby promotes a significant contribution from single-star models to late BSGs, at the cost of a synthetic MS population slightly offset from the empirical TAMS. 
In general, as the late BSGs and RSGs are drawn from the same single-star population, any choice of mixing parameters that increases one fraction necessarily decreases the other. The early BSG gap, by contrast, persists for every combination of
mixing-parameter efficiencies we examined.  

In the merger products, increasing the core-overshooting efficiency causes their primary stars to have larger He core masses. At SMC metallicity (\edfig~\ref{fig:hrd_mergers_SMC}), however, this change only has a second-order effect: the outcomes from both merger types are largely unchanged between $\alpha_\mathrm{ov}=0.335$ and $0.500$. In an SMC population built with single-star models that have $\alpha_\mathrm{ov}=0.500$, post-MS BSGs are hardly produced (\edfig~\ref{fig:hrd_singles_SMC}); the entire post-MS BSG population in this case will have to be supplied by post-MS mergers. At solar metallicity the choice may matter more (\edfig~\ref{fig:hrd_mergers_solar}), as a higher core-overshooting efficiency results in more RSGs from the pure-accretion merger channel. Overall though, mergers produce a large number of BSGs independent of the core overshooting efficiency, unlike in single-star models. 

At solar metallicity the pure-accretion population shifts to cooler temperatures, with a larger share of its core He-burning stars appearing as RSGs than at SMC metallicity (\edfigs~\ref{fig:BSG_RSG_panel_solar} and  ~\ref{fig:hrd_mergers_solar}). The shift follows from the higher envelope opacities and larger core masses of these models at solar metallicity. Pure-accretion merger models copiously produce core He-burning BSGs at solar metallicity as well, as do the products of accretion-with-mixing mergers. The core He-burning lifetimes and relative birth probabilities of post-MS merger products are also not largely impacted by the choice of single-star mixing assumptions.

While varying the single-star mixing parameters only redistributes stars between the late BSGs and RSGs, including post-MS merger products supplies the missing late BSGs as well as the early BSGs that single-star models do not produce. Their inclusion
therefore resolves the blue supergiant problem independently of metallicity and of the assumed single-star mixing, and in particular fills the early BSG gap that single-star population models cannot populate.

\subsubsection{Stellar wind mass-loss}
A comprehensive view of the evolution of massive binary stars is hampered by its complexity. While, for a given metallicity, the initial stellar mass is the dominant parameter affecting the evolution, initial orbital period and mass ratio are equally relevant for binary evolution. Uncertainties in important physics parameters increase the number of possible evolutionary pathways. Among these physical uncertainties, a key source of variability comes from the adopted stellar wind prescriptions. Mass-loss rates can vary by orders of magnitude depending on both the specific mass-loss fits used, and the transition conditions adopted to switch between them across different evolutionary phases \citep{romagnolo2026_1,romagnolo2026_2}. Furthermore, episodic mass loss such as Luminous Blue Variable (LBV) eruptions (e.g., \citealp{cheng2024,pauli2026}), or strong coupling between rotation and optically thick winds \citep{boco2025,romagnolo2026_2}, can deeply change the evolutionary trajectories and resulting macroscopic picture of massive star populations. While this implies that our discussion of unaccounted pathways and their possible contributions to our population synthesis remains necessarily incomplete, we want to address here the perhaps most relevant one, referring to partially-stripped donor stars, which we discuss below.

\subsubsection{On partially-stripped stars}
The relevance of partially-stripped (PS) stars depends on the behaviour of single star evolution. In the majority of massive single star models, the radius increases drastically immediately after core hydrogen exhaustion, and the models become red supergiants (as long
as wind-stripping is avoided). In this case, the hydrogen-rich envelope of the mass donors of mass-transferring binaries
is nearly completely removed on a short (thermal) timescale \footnote{\citet{ercolino2023} found a small fraction of the
donor stars in models for wide interacting binaries to retain significant envelope fractions, which we ignore here.}.
However, a small amount of hydrogen is always retained, which needs to be removed through winds or, more importantly,
through hydrogen shell burning before the donors settle close to the He-main sequence.

Triggered by the observation of some such binaries (which were often first mistaken for black hole binaries), \citet{dutta2024} investigated the expected fraction of such PS stars in massive star populations of
different metallicities. While they found that the PS-phase of these donor stars may last for up to 10\%
of their core-helium-burning lifetime, more than half of this time is spent with high effective temperatures,
to the left of the TAMS, where they conclude that PS stars contribute less than 1\% of stars in a massive MS
population. Assuming that post-MS merger and stable post-MS mass transfer occur roughly equally often, the
merger products would then outnumber the PS stars amongst the supergiants by about 100:1, assuming they would spend all of their core He-burning as supergiants to the right of the TAMS, and applying the boost factors for their extended helium burning lifetime and their elevated birth probability (which do not apply to PS stars).

The situation would be different if isolated massive post-MS stars were to evolve towards the RSG regime
on a nuclear timescale. Whether such evolution occurs in stellar models is strongly dependent on assumptions
concerning internal mixing processes, with the overall trend that this slow expansion is more likely the smaller
the initial metallicity of the models \citep{ou2023}. In particular, it is not expected at solar metallicity.
\citet{schootemeijer2019} found that in order to obtain slowly expanding models for SMC metallicity, rather inefficient
convective core overshooting is required.
The recent discoveries of the terminal age main sequences in Galactic \citep{deburgos2025} and SMC \citep{lennon2026}
massive star populations advocate a significant overshooting, which renders this scenario indeed unlikely for the Milky Way, as well as for stars below $\sim 16\,$M$_{\odot}$ in the SMC.
However, other mixing processes could contribute in unforeseen ways, so we briefly discuss here the possible consequences
of slowly expanding massive stars for our SMC population analysis.

It is a key feature in massive star models that upon hydrogen exhaustion in the core, the helium core contracts, which
leads to an expansion of the hydrogen envelope on the thermal timescale. That is, also in the scenario of ``slowly
expanding'' post-MS stars, the models evolve rapidly rightward from the TAMS, and achieve thermal equilibrium
only at significantly cooler surface temperatures (we call them ``cool BSGs'' below). So also in this case, based on
single star evolution, we would  expect to observe a post-MS gap in the HR diagram.

In interacting binary systems, the evolution of the shorter period (Case\,A) binaries would occur as for rapidly
expanding stars. In the widest binaries, interaction would occur only at the end or after core He burning,
such that we would expect a number of pre-interaction binaries as cool supergiants with MS companions,
alongside cool supergiants from stars born single. For intermediate orbital periods, however, we expect nuclear timescale
mass transfer during core helium burning, since the donor star expands on a nuclear timescale. The evolution
of corresponding massive binary models has been explored in detail by \citet{klencki2022}. These authors find that
a significant fraction of their luminous donor stars (log$_{10}(L/\mathrm{L}_{\odot}) > 4.7$) in such systems
could contribute to an observed BSG population. Assuming that the synthetic population
in their Fig.\,A5 is representative, and that we have a similar number of merging and mass transferring systems,
we estimate their possible contribution to be roughly 10\%, where the merger contribution is again boosted due to lifetime and
birth probability. We hence estimate the ratio of partially-stripped stars to merger products to be roughly 1:10.

Fortunately, the interacting binaries with slowly expanding donors should be easily identified. In the cool supergiant regime,
about half of them are expected to undergo mass transfer \citep{klencki2022}, such that they cannot be mistaken as single stars.
And in the other half, the companion to the mass donor will be massive and perhaps even dominate the light. While in many of
them, the donor will fill a significant fraction of its Roche volume such that the photometric variability will be significant,
even those where the donor star did strongly shrink, multi-epoch spectroscopy such as that performed in the BLOeM survey will easily identify the binary nature of such systems.

Still, in the scenario of slowly expanding post-main sequence stars, a significant number of cool supergiants in pre- and post-interaction binaries, in currently mass transferring binaries, and in stars born single are to be expected, alongside
post-MS merger products from binaries with small initial mass ratios. It remains uncertain which of these classes of
stars will dominate the cool BSG population in this scenario. However, the dominance of the post-MS merger products
amongst all core-helium-burning stars remains unaffected.

\subsection{Observational methods}
\label{app:obs_methods}
We combine three sets of observational data to assess the number of post-MS massive stars in the SMC: Gaia DR3 \citep{gaia2023}, Surveying the Agents of Galaxy Evolution in the Tidally Stripped, Low Metallicity Small Magellanic Cloud (SAGE-SMC) \citep{gordon2011, boyer2011} and the Binarity at Low Metallicity (BLOeM) campaign \citep{Shenar2024}.  We select post-MS massive stars from Gaia DR3 sources within $2.6^\circ$ of the SMC centre, by applying the empirically derived TAMS line \citep{lennon2026}. Only post-MS stars with parallax measurements consistent with zero within $5\sigma$  and proper motions consistent with the SMC average within $15\sigma$ are retained. We restrict this sample to stars brighter than $G=16.5$ and to those falling above the single-star evolutionary track for an initial mass of $8\,\Msun$ in the Gaia colour-magnitude diagram, as per the BLOeM campaign selection criteria for massive stars.

We remove OBe stars by cross-matching the Gaia catalogue with the SAGE-SMC catalogue (see below).
Once OBe stars have been removed from the sample using SAGE data we implement two criteria in the Gaia colour-magnitude diagram to select post-MS stars.
First, we use single-star evolutionary models from~\citet{schootemeijer2019} and \citet{Hastings2021} appropriate for the SMC and apply a bolometric correction from MIST models \citep{choi2016, 2016ApJS..222....8D} to remove stars with initial masses below 8\Msun.
Second, we apply the empirical TAMS determined by~\citet{lennon2026} to remove main-sequence stars.
Finally, we split the resulting post-MS star catalogue into three coarse groups to compare with models: early-BSGs, late-BSGs, and RSGs.

Similar methods of locating the TAMS have been developed in different galaxies \citep{lennon2010A, vink2010, deburgos2025}. We choose the BLOeM results and, consequently, the SMC to compare the predictions from the models because \citet{lennon2026} determined the TAMS position for massive stars throughout the SMC, whereas the other results are more location-specific, such as the 30~Doradus region in the LMC \citep{lennon2010A, vink2010}, or determined for Galactic massive stars \citep{deburgos2025}.

\subsubsection{Assessing uncertainties on observed statistics}

A potential source of uncertainty in the number statistics of post-MS massive stars is the placement of the TAMS in the CMD.
To estimate how the placement of the TAMS affects the statistics, we assume a range of visual extinction (A$_{\rm V}$) values.
The location of the TAMS in the Gaia CMD is a function of the assumed A$_{\rm V}$ value such that for higher values the TAMS line is shifted to higher values of $BP-RP$.
We assume A$_{\rm V}$ in the range $0.20 < {\rm A}_{\rm V} < 0.50$, corresponding to $0.16 < {\rm A}_{\rm G} < 0.39$ using the adopted conversions from~\citet{Wang2019}.
This results in between 1879 (A$_{\rm V}=0.20$) and 2004 (A$_{\rm V}=0.50$) post-MS stars in the SMC.
The final quoted value is the result of assuming our preferred average $A_{\rm V}=0.35$, consistent with~\citet{schootemeijer2019,patrick2022,Shenar2024}. The uncertainties are determined by sampling the assumed average extinction over the range above, together with the luminosity uncertainty on the RSG sample, and
taking the 16th and 84th percentiles of each of the three populations described
below; this results in $1924\pm129$ massive post-MS stars in the SMC.

\citet{patrick2022} argued that A$_{\rm V}=0.35$ is a reasonable extinction estimate for the majority of massive stars in the SMC, following~\citet{schootemeijer2019}.
Independently, \citet{Gordon2024} showed that the SMC extinction curve is a function of location within the SMC.
While some small, dense regions of the SMC are characterised by higher intrinsic levels of extinction~\citep{Zaritsky2002,Gordon2024} than our assumed range, the average properties of the SMC tend towards small extinction values, which are well represented in the range we adopt.
Increasing the assumed A$_{\rm V}$ has a relatively minor effect on our results given that beyond around A$_{\rm V}=0.75$, the RSG population dominates the statistics.
For example, to represent an extreme assumption, we select A$_{\rm V}=1.25$ for the average value of the entire sample, which we note is outside the range adopted above: for context, the largest A$_{\rm V}$ measured by \citet{Gordon2024} is 1.17.
This results in a value within 3$\sigma$ of our quoted value.
Assuming a smaller average extinction value has a more dramatic effect on the statistics.
Assuming A$_{\rm V}=0.1$ for the entire sample, which can also be thought of as an extreme assumption, results in more than a 3$\sigma$ change in the overall statistics: two of the 29 stars in the \citet{Gordon2024} sample have A$_{\rm V}$ smaller than this.

In summary, although the assumed extinction significantly affects the location of the TAMS on the CMD, the overall statistics are relatively robust to this choice.
From this analysis we conclude that the dominant source of uncertainty in the post-MS statistics is not the identification of the TAMS on the HR diagram; rather, the uncertainty introduced by assuming an average, fixed extinction value for the entire post-MS sample dominates the error budget.
Refining these statistics requires detailed stellar parameters, taking into account the contaminating effect of companions, for a larger fraction of the evolved SMC massive-star population such that this analysis could be performed on the HR diagram.

The TAMS placement in the CMD affects the numbers of early-BSGs but has little effect on the late-BSG numbers and none on the RSGs.
In contrast to the overall sample, the smaller the assumed A$_{\rm V}$, the larger the number of early-BSGs. 
However, unlike the overall sample, this results in more than a factor of 10 difference in the number of early-BSGs in the range $0.1 < {\rm A}_{\rm V} < 1.25$.
Assessing the statistics within the more
realistic range of $0.2 < {\rm A}_{\rm V} < 0.5$, we determine the number of early-BSGs to be $N_{\rm early\,BSG}=413^{+82}_{-101}$.

The largest uncertainty that affects the number of late-BSGs is the division between early- and late-BSGs.
The number density of stars on the boundary between the late-BSGs and the RSGs is such that the exact division between the samples contributes minimally to the error budget, and we therefore select the boundary between these samples as the point where the number density as a function of $BP-RP$ is minimised.
The separation between the early- and late-BSGs is driven by the results of the BLOeM multiplicity studies~\citep{britavskiy2025,patrick2025}, which were ultimately determined based on the combination of a number density drop and a change in the observed radial velocity variability.
The frequency and orbital period distribution of binary systems that were discovered by these studies support this division, although it can be examined further only with a critical assessment of the orbital configuration distributions.
The division between early- and late-BSGs adopted in this study is determined by the distribution of $BP-RP$ colours of the sample of \citet{patrick2025} at the 5th percentile level, i.e., the $BP-RP$ colour redwards of which 95\% of that sample lies. This roughly corresponds to an effective temperature of 14.5\,kK. This division shifts with the assumed extinction: the range $0.20 < {\rm A}_{\rm V} < 0.50$ corresponds to $\approx \pm0.06$ in $BP-RP$, or roughly $\pm2000$\,K. Sampling over this range, the resulting number of late-BSGs in the SMC is $N_{\rm late\,BSG}=726^{+149}_{-114}$.


Unlike the other samples, stellar parameters are available for the entire RSG sample. Therefore, the RSG sample is selected based on the measured stellar parameters from~\citet{yang2023}.
To best match the selection of the early- and late-BSGs, we select all RSGs with luminosities log$_{10} (L/\mathrm{L}_\odot) > 4.0$. This is approximately the luminosity above which an $\sim8\,\Msun$ single-star model spends most of its RSG phase \citep{schootemeijer2019, yang2023}. 
To assess the uncertainties in the RSG statistics, rather than considering their colours and magnitudes as with the other samples, we consider the uncertainties in the individual luminosity measurements from~\citet{yang2023}.
We assume an average, pessimistic luminosity error of $\pm0.075$\,dex based on the uncertainties of similar spectral energy distribution analyses of SMC RSGs~\citep[e.g.][]{patrick2025b}. This is larger than the typical error of less than 5\% ($\approx0.02$\,dex) quoted by~\citet{yang2023}. Taking into account uncertainties in the luminosity measurements, we determine the number of RSGs in the SMC to be $N_{\rm RSG}=785\pm125$.

\subsubsection{Uncertainties in the observed population of massive stars in the SMC} \label{gaia_massive_stars}
Not all massive stars are in Gaia DR3, but we argue that the vast majority of post-MS massive stars appear in this catalogue. Gaia has limitations within dense cluster environments. However, in one of the densest young clusters in the SMC that contains evolved massive stars, NGC\,330, Gaia DR3 reliably recovers photometry for the known evolved star population of this cluster~\citep{Patrick2020,Bodensteiner2020}.

\subsubsection{Multiplicity measurements of SMC massive stars} \label{obs_multi}

Comparing multiplicity statistics between different samples of stars requires careful consideration of the inherent observational biases and orbital configurations that the observations are sensitive to.
One of the reasons the BLOeM campaign is so valuable is that it allows a direct quantitative comparison between different samples of stars using the same technique with the same observational setup.
For the post-MS stars, however, this partially breaks down because of the differences in the radial velocity variability statistics for the different samples.
For example, whereas the studies of~\citet{sana2025,villasenor2025} and~\citet{britavskiy2025} used a limit of 20\,km\,s$^{-1}$ for their multiplicity analyses, for OBe stars and for late-BSGs this limit was found to be inappropriate given the properties of the samples~\citep{bodensteiner2025,patrick2025}.
In particular, in~\citet{patrick2025}, so few binaries were detected and no reliable orbital solutions were found that the underlying orbital configuration distributions used to determine the bias-corrected multiplicity fractions are uncertain.
In addition, the different samples studied in the first cohort of BLOeM publications were based on spectral types rather than the stellar parameters of~\citet{bestenlehner2025} and the TAMS result of~\citet{lennon2026} that have since become available.
These latter two points in particular affect the results of the early-BSGs.

Based on these limitations, and pending future BLOeM results with a larger observational baseline and therefore greater sensitivity, we choose not to quantitatively compare the multiplicity results of BLOeM with the models.
To do so would require a fundamental re-evaluation of the multiplicity fractions presented in~\citet{britavskiy2025} and \citet{patrick2025} using unpublished data, which is beyond the scope of the current manuscript.

\subsubsection{Identification of OBe stars} \label{obs_obe}
\begin{extendeddata}
\centering
  \includegraphics[width=0.8\linewidth]{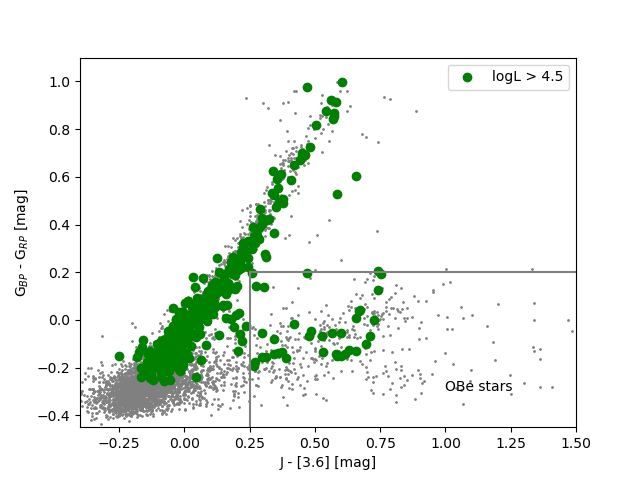}
  \caption{\textbf{Gaia $G_{\mathrm{BP-RP}}$ vs. $J - [3.6]$ colour-colour diagram for SMC massive stars. This figure illustrates the selection criteria used to identify OBe stars in the SMC.} The grey box shows the selection criteria, which are based on those of \citet{Schootemeijer2022}. Grey dots show all stars in the sample; green circles mark those with $\log_{10}(L/\mathrm{L}_\odot) > 4.5$. All stars within the grey box are removed from the statistical analysis presented above.}
  \label{fig:obe_gaia}
\end{extendeddata}
OBe stars are identified in BLOeM via the appearance of emission lines in their spectra.
Extended Data Fig.~\ref{fig:obe_gaia} demonstrates the selection criteria used to identify OBe stars within the Gaia sample, where BLOeM spectra are unavailable.
These selection criteria are similar to those used in \citet{Schootemeijer2022}, which relies on the detection of an infrared excess as a signature of an additional component present in the spectral energy distribution, typically associated with a disc.

Using the methodology presented here we identify 479 stars that display OBe characteristics.
We note, however, that this detection process is not intended to result in a complete list of OBe stars in the SMC; rather, the aim is to remove stars that could potentially contaminate the statistics of post-MS massive stars.
Of the 479 detected, 199 would be classified as MS stars as determined by the Gaia CMD analysis and 280 would be included in the post-MS star sample.
Of the 280 that would contaminate the post-MS sample, 87\% fall in the early-BSG parameter space and the remaining 13\% in the late-BSG sample.

\subsubsection{Notes on YSGs and RSGs} \label{obs_rsgs}

We note that other choices of RSG catalogues are available for the SMC, such as~\citet{Massey2021}. As the samples, particularly at high luminosities, are very similar, our results are not sensitive to this choice. In this manuscript we choose not to differentiate yellow supergiants (YSGs); rather, the small number of YSGs in the SMC is split between the late-BSG and RSG categories that we adopt.

The RSGs appear slightly offset in colour from the evolutionary track in Fig.~\ref{fig:SMC_data} and our synthetic population. This does not affect our RSG sample, which is drawn from the catalogue of \citet{yang2023} using their luminosities, independently of the evolutionary track. The colours of RSGs are challenging to model, as strong TiO absorption bands are not reproduced consistently with the rest of the spectrum by model atmospheres \citep{davies2013, gonzaleztora2021}. RSGs can also suffer higher extinction than neighbouring stars \citep{beasor2016}, and thus appear redder than expected for the average A$_{\rm V}$ that we adopt. Their effective temperatures similarly depend on the method and calibration used \citep{davies2013, dorda2016, dewit2023}. In this work, we therefore do not aim to reproduce the observed RSG temperatures exactly, but only compare the relative numbers of supergiants in each class. Both the observed and synthetic RSG populations lie well within the temperature range that we adopt for this class ($\log \mathrm{T}_{\mathrm{eff}} < 3.8$).

\backmatter

\bmhead{Acknowledgements}
L.A.A. acknowledges support from the Conselho Nacional de Desenvolvimento Cient\'{i}fico e Tecnol\'{o}gico (No. 313032/2025-4). S.R.B. acknowledges support from the `Viera y Clavijo' postdoctoral program, funded by the Consejer\'{i}a de Econom\'{i}a, Conocimiento y Empleo del Gobierno de Canarias through the ACIISI, and by the Universidad de La Laguna. S.R.B. also acknowledges funding from the Spanish Government Ministerio de Ciencia e Innovaci\'{o}n and Agencia Estatal de Investigaci\'{o}n (10.13039/501100011033/FEDER, UE) under grant PID2024-159329NB-C21. A.G. acknowledges support from the Isaac Newton Trust (University of Cambridge). I.M. acknowledges support from the Australian Research Council (ARC) Centre of Excellence for Gravitational Wave Discovery (OzGrav), through project number CE230100016. J.A.G. acknowledges support from NASA through the Hubble Fellowship Program, awarded by the Space Telescope Science Institute under contract NAS5-26555. J.H. gratefully acknowledges UK Research and Innovation (UKRI) in the form of a Frontier Research grant under the UK government's ERC Horizon Europe funding guarantee (SYMPHONY; PI Bowman; grant number: EP/Y031059/1). L.M.O. acknowledges support from the DFG grant 529885128. L.R.P. acknowledges support by grants PID2022-140483NB-C22, PID2022-137779OB-C41 and PID2025-168387OB-I00 funded by MCIN/AEI. D.P. acknowledges financial support from the FWO in the form of a junior postdoctoral fellowship No. 1256225N. S.R. is a Postdoctoral Researcher of the Fonds de la Recherche Scientifique - FNRS (Belgium) with support provided by the L'Or\'{e}al-UNESCO For Women In Science Programme. A.A.C.S. acknowledges support by the Deutsche Forschungsgemeinschaft (DFG, German Research Foundation) in the form of an Emmy Noether Research Group, Project-ID 445674056 (SA4064/1-1, PI Sander). A.A.C.S. further acknowledges support from the Deutsches Zentrum f\"{u}r Luft- und Raumfahrt (DLR) grants 50 OR 2509 (PI: A.A.C.\ Sander) and 50 OR 2306 (PI: V.\ Ramachandran/A.A.C.\ Sander) as well as from the Federal Ministry of Research, Technology, and Space (BMFTR) and the Baden-W\"{u}rttemberg Ministry of Science as part of the Excellence Strategy of the German Federal and State Governments. This project was co-funded by the European Union (Project 101183150, OCEANS). T.S. acknowledges support from the Israel Science Foundation (ISF) under grant number 0603225041 and from the European Research Council (ERC) under the European Union's Horizon Europe 2020 research and innovation program (grant agreement 101164755/METAL). J.I.V. acknowledges support from the European Research Council for the ERC Advanced Grant 101054731. X.-T.X. acknowledges the support from the National Natural Science Foundation of China (Grant No. 12603055).

\bmhead{Data availability}
The MESA (v. 24.08.1.) stellar models and input files computed in this work will be made publicly available on Zenodo upon publication. The Gaia DR3 data are available from the Gaia archive (\url{https://gea.esac.esa.int/archive/}). The SAGE-SMC infrared photometry used to identify OBe stars is described in \citet{gordon2011} and \citet{boyer2011}. The red supergiant catalogue is published in \citet{yang2023}, and the BLOeM classifications in the BLOeM papers cited in Methods.

\bmhead{Code availability}
MESA is publicly available at \url{https://docs.mesastar.org}. 

\bmhead{Competing interests}
The authors declare no competing interests.





\bibliography{master}

\end{document}